\newif\ifrevtexavailable
\IfFileExists{revtex4-2.cls}{
\revtexavailabletrue
\documentclass[aps,prd,onecolumn,eqsecnum,amsmath,nofootinbib,superscriptaddress,preprintnumbers]{revtex4-2}
}{
  \revtexavailablefalse
  \documentclass[11pt,a4paper]{article}
}
\usepackage[T1]{fontenc}
\usepackage{graphicx}
\usepackage{lmodern}
\usepackage{placeins}
\usepackage{amsmath,amssymb,bm,mathtools}
\usepackage{booktabs}
\usepackage{xcolor}
\usepackage[colorlinks=true,linkcolor=blue,citecolor=blue,urlcolor=blue]{hyperref}
\ifrevtexavailable\else
\usepackage[margin=25mm]{geometry}
\usepackage[numbers,sort&compress]{natbib}
\numberwithin{equation}{section}

\fi
\newcommand{\dd}{\mathrm d}
\newcommand{\Lie}{\mathcal L}
\newcommand{\Hh}{\mathcal H^+}
\newcommand{\Ii}{\mathcal I^+}
\newcommand{\bep}{\boldsymbol\epsilon}
\newcommand{\bTh}{\boldsymbol\Theta}
\newcommand{\bom}{\boldsymbol\omega}

\newcommand{\cE}{\mathcal E}
\newcommand{\cF}{\mathcal F}

\allowdisplaybreaks[2]
\hypersetup{
  pdftitle={Dynamical black hole entropy and spontaneous scalarization in Einstein-Maxwell-scalar theory},
  pdfauthor={Wen-Tao Fu, Ming-Fei Ji, Yu-Sen Zhou, Li-Ming Cao}
}

\begin{document}
\title{Dynamical black hole entropy and spontaneous scalarization in Einstein--Maxwell--scalar theory}
\preprint{\hfill {\small {ICTS-USTC/PCFT-26-97}}}
\ifrevtexavailable
\author{Wen-Tao Fu}
\email{fuwentao2024@mail.ustc.edu.cn}
\affiliation{Interdisciplinary Center for Theoretical Study and Department of Modern Physics, University of Science and Technology of China, Hefei, Anhui 230026, China}
\author{Ming-Fei Ji}
\email{jimingfei@mail.ustc.edu.cn}
\affiliation{Interdisciplinary Center for Theoretical Study and Department of Modern Physics, University of Science and Technology of China, Hefei, Anhui 230026, China}
\author{Yu-Sen Zhou}
\email{zhou\_ys@mail.ustc.edu.cn}
\affiliation{Interdisciplinary Center for Theoretical Study and Department of Modern Physics, University of Science and Technology of China, Hefei, Anhui 230026, China}
\author{Li-Ming Cao}
\email{caolm@ustc.edu.cn}
\affiliation{Interdisciplinary Center for Theoretical Study and Department of Modern Physics, University of Science and Technology of China, Hefei, Anhui 230026, China}
\affiliation{Peng Huanwu Center for Fundamental Theory, Hefei, Anhui 230026, China}
\else
\author{Wen-Tao Fu, Ming-Fei Ji, Yu-Sen Zhou, and Li-Ming Cao\\[4pt]
\small Interdisciplinary Center for Theoretical Study and Department of Modern Physics,\\
\small University of Science and Technology of China, Hefei, Anhui 230026, China\\
\small Peng Huanwu Center for Fundamental Theory, Hefei, Anhui 230026, China}
\fi
\date{\today}
\ifrevtexavailable\else\maketitle\fi

\begin{abstract}
We relate early scalar growth, dynamical entropy production, and stationary entropy differences in Einstein--Maxwell--scalar theory. For a nonextremal Reissner--Nordstr\"om black hole with an even scalar--Maxwell coupling, we derive a second-order balance law with nonnegative entropy production. The entropy variation is proportional to the area variation of a nearby apparent-horizon cross section. Near the first spherical instability, the critical scalar mode determines the flux fractions at the horizon and infinity and the linear dependence of the growth rate on the difference between the coupling and its critical value. The stationary entropy difference has a positive quartic coefficient for the exponential coupling, as follows from the quartic term of the exact ADM mass functional at fixed horizon area and charge. At fixed charge and coupling, the Landau-type mass expansion also determines the finite jump in the inverse heat capacity at the bifurcation point. On a smooth branch associated with a single critical mode, the entropy difference at equal ADM mass and charge is proportional to the squared growth rate. At fixed amplitude of the growing scalar mode on the horizon, this difference is also proportional to the dynamical entropy-production rate. Independent eigenvalue and nonlinear stationary calculations support the relation between the growth rate and the entropy difference.
\end{abstract}
\ifrevtexavailable\maketitle\fi

\section{Introduction}
\label{sec:introduction}

Black hole entropy connects horizon geometry to thermodynamics \cite{Bekenstein:1973ur,Bardeen:1973gs,Hawking:1975vcx}. In diffeomorphism-covariant theories of gravity, a Noether-charge formula gives the stationary entropy \cite{Wald:1993nt,Iyer:1994ys}. To relate entropy changes to energy crossing the horizon during evolution, Hollands, Wald, and Zhang proposed a dynamical entropy with an expansion correction \cite{Hollands:2024vbe}. Subsequent work has studied its geometric interpretation and extensions with matter \cite{Visser:2024pwz,Kong:2025entropy,Furugori:2025pmn,Visser:2026charged,Jia:2026entropy}, including second-order analyses in Einstein and Einstein--Maxwell theory \cite{Fu:2026itf,2607.12794}.

Spontaneous scalarization provides a concrete setting in which to examine this dynamical entropy during the growth of an instability \cite{Damour:1993hw,2211.01766}. In Einstein--Maxwell--scalar (EMS) theory, the coupling between the scalar and Maxwell fields can destabilize Reissner--Nordstr\"om (RN) black holes and generate scalarized branches with higher stationary entropy than RN at equal mass and charge \cite{Herdeiro:2018wub,Fernandes:2019rez}. The critical couplings and perturbative stability of these solutions have been investigated \cite{1808.02609,Hod:2019cloud,Hod:2020cloud,1812.03604,1904.09864}. Numerical evolution also exhibits an early stage dominated by the unstable scalar mode \cite{2205.07538}. With higher-order scalar--Maxwell couplings, nonlinear scalarization can also exhibit critical behavior \cite{Zhang:2022critical,Jiang:2024critical}. Landau-type descriptions of scalarization have also been developed~\cite{Khalil:2019scalarization,Yang:2026tricritical}, and the discontinuity in the heat capacity at the bifurcation has been studied~\cite{Santos:2022quasibald}.

To connect scalar growth with entropy production, we combine the horizon Raychaudhuri equation with the canonical-energy framework of Hollands and Wald and its extension by Keir \cite{Hollands:2012sf,1306.6087}. The resulting second-order balance law relates changes in the modified canonical energy of the exterior to nonnegative entropy production and outgoing radiation. A nearby apparent-horizon cross section has an area variation proportional to the entropy variation. Near the first spherical instability, we derive the linear dependence of the growth rate on the coupling from the critical scalar profile and use the growing mode to calculate the entropy production and the absorbed and radiated flux fractions.

Our stationary comparison uses scalarized and RN black holes of equal ADM mass and charge. For the exponential coupling, an exact ADM mass functional gives a positive leading entropy difference that is quartic in the horizon scalar amplitude. At fixed charge and coupling, the entropy difference is quadratic in the deviation of the ADM mass from its value at the bifurcation. The Landau-type expansion of the mass functional determines the coefficient of this quadratic scaling and relates the finite jump in the inverse heat capacity to the quartic mass coefficient. On a smooth branch emerging from RN, this entropy difference is proportional to the squared growth rate and, at fixed dynamical horizon scalar amplitude, to the entropy-production rate. Independent calculations of unstable modes and stationary solutions test the relation between growth and stationary entropy and the dependence of the stationary horizon scalar amplitude on the coupling.

We organize the paper as follows. Section~\ref{sec:geometry} introduces the EMS theory, perturbative family, and nearby apparent-horizon cross sections. In Section~\ref{sec:entropy}, we derive the canonical-energy fluxes and second-order entropy law. Section~\ref{sec:critical} analyzes the instability, growth coefficient, and entropy production, including numerical checks. We develop and test the stationary entropy expansion and its connection to dynamics and analyze the thermodynamic response at the bifurcation in Section~\ref{sec:nonlinear}. The appendices provide the radial asymptotics, stationary branch expansion, construction of the ADM mass functional, and numerical methods.

Throughout, the signature is $(-,+,+,+)$ and the units are $G=c=\hbar=k_{\rm B}=1$. Unless stated otherwise, variations are taken at fixed coupling parameters, with $\varphi\to0$ at infinity.

\section{Scalar sector and horizon geometry}
\label{sec:geometry}

We set up the scalar perturbations of RN and compute the displacement and area variation of nearby apparent-horizon cross sections at second order.

\subsection{EMS theory and perturbative family}

The EMS theory is defined by the Lagrangian \cite{Herdeiro:2018wub,Fernandes:2019rez},
\begin{equation}
 \boldsymbol L=\frac{1}{16\pi}\bep
 \left[R-2\nabla_a\varphi\nabla^a\varphi-f(\varphi)F_{ab}F^{ab}\right].
 \label{eq:lagrangian}
\end{equation}
The spacetime volume form is $\bep$, and $\varphi$ is a real dimensionless scalar. The Maxwell field strength is $F_{ab}=2\nabla_{[a}A_{b]}$, and $\Box=\nabla_a\nabla^a$. We assume that the smooth coupling satisfies
\begin{equation}
 f(0)=1,\qquad \left.\frac{\dd f}{\dd\varphi}\right|_{\varphi=0}=0,\qquad
 f(-\varphi)=f(\varphi),\qquad f(\varphi)>0.
 \label{eq:couplingconditions}
\end{equation}
The first two conditions recover the standard Maxwell term and admit the RN solution with $\varphi=0$, while $f>0$ preserves the sign of the Maxwell kinetic term. We define $\alpha=\frac12\left.\frac{\dd^2 f}{\dd\varphi^2}\right|_{\varphi=0}$ and use $f(\varphi)=e^{\alpha\varphi^2}$, with $\alpha>0$, for the explicit nonlinear calculations. Our sign convention for $\alpha$ is opposite to that of~\cite{Herdeiro:2018wub}. The dynamical fields are $\Phi=(g_{ab},A_a,\varphi)$, and Einstein's equation reads
\begin{equation}
 G_{ab}=8\pi T_{ab},
 \label{eq:einstein}
\end{equation}
where
\begin{equation}
 \begin{split}
  T_{ab}=\frac{1}{4\pi}\biggl[
  \nabla_a\varphi\nabla_b\varphi
  -\frac12g_{ab}(\nabla\varphi)^2
  +f(\varphi)
  \left(F_{ac}F_b{}^c-\frac14g_{ab}F^2\right)
  \biggr].
 \end{split}
 \label{eq:stresstensor}
\end{equation}
The Maxwell and scalar equations are
\begin{equation}
 \nabla_a(fF^{ab})=0,\qquad
 \Box\varphi=\frac14\frac{\dd f}{\dd\varphi}F^2.
 \label{eq:scalarmaxwell}
\end{equation}
We impose $\varphi\to0$ at infinity and define the electric charge by
\begin{equation}
 Q=\frac1{4\pi}\int_{S^2_\infty}f\,{*F},
 \label{eq:charge}
\end{equation}
where $S^2_\infty$ is a two-sphere at spatial infinity, $*$ denotes the Hodge dual, and the orientation fixes the sign of $Q$. Maxwell's equation~\eqref{eq:scalarmaxwell} ensures charge conservation in the absence of charged sources.

The background is a stationary, nonextremal electric RN black hole with metric
\begin{equation}
 \dd s^2=-N\dd t^2+\frac{\dd r^2}{N}
 +r^2\dd\Omega_2^2,
 \label{eq:RN}
\end{equation}
where $N=1-2M_0/r+Q^2/r^2$. The horizon radii and outer surface gravity are
\begin{equation}
 r_\pm=M_0\pm\sqrt{M_0^2-Q^2},\qquad
 \kappa=\frac{r_+-r_-}{2r_+^2}>0.
\end{equation}
The reference RN black hole has fixed ADM mass $M_0$. We assume $0<|Q|<M_0$. The electromagnetic invariant is $F^2=-2Q^2/r^4$, and the horizon area is $4\pi r_+^2$.

For time-dependent scalar perturbations, we choose a one-parameter family about RN in which $s\to-s$ acts as the reflection $\varphi\to-\varphi$. The scalar field is then odd in $s$, whereas the metric and Maxwell field are even:
\begin{equation}
  \begin{aligned}
    \varphi(s)&=s\delta\varphi+O(s^3),\\
    g_{ab}(s)&=g_{ab}
      +\frac{s^2}{2}\delta^2g_{ab}+O(s^4),\\
    A_a(s)&=A_a
      +\frac{s^2}{2}\delta^2A_a+O(s^4).
  \end{aligned}
  \label{eq:family}
\end{equation}
The symbols $\delta$ and $\delta^2$ denote derivatives with respect to $s$ at $s=0$. We exclude independent first-order electrovacuum perturbations by setting $\delta g_{ab}=\delta A_a=0$. This is consistent with the linearized equations because $\delta f=0$ and the scalar stress tensor starts at second order. The scalar perturbation couples to the background electromagnetic field. At second order, $\delta^2f=2\alpha(\delta\varphi)^2$ and $\delta^2(\nabla_a\varphi\nabla_b\varphi) =2\nabla_a\delta\varphi\nabla_b\delta\varphi$ source metric and Maxwell backreaction through Eqs.~\eqref{eq:einstein} and~\eqref{eq:scalarmaxwell}.

\subsection{Local apparent horizons}

Near the background future horizon $\Hh$, we use the affine Gaussian null coordinates of~\cite{Fu:2026itf,2607.12794}:
\begin{equation}
 \dd s^2=-2\dd u\dd v-u^2a\,\dd v^2
 -2ub_i\dd v\dd x^i+\gamma_{ij}\dd x^i\dd x^j.
 \label{eq:GNC}
\end{equation}
The hypersurface $u=0$ coincides with the background horizon and remains null under perturbations, with $v$ affine along its generators. The null normals and background Killing generator satisfy
\begin{equation}
 k^a=(\partial_v)^a,\qquad l^a=(\partial_u)^a,
 \qquad k\cdot l=-1,
 \qquad \xi^a=\kappa(vk^a-ul^a).
 \label{eq:generators}
\end{equation}
On the segment $0<v_1\leq v\leq v_2$, we hold $k^a$ and $l^a$ fixed under perturbations in the affine horizon gauge. The null expansions on a cross section $\mathcal C(v)$ of $u=0$ with area element $\dd A=\sqrt{\det\gamma}\,\dd^2x$ are
\begin{equation}
 \theta_v=\frac12\gamma^{ij}\partial_v\gamma_{ij},\qquad
 \theta_u=\frac12\gamma^{ij}\partial_u\gamma_{ij}.
 \label{eq:expansions}
\end{equation}
On RN, $\theta_v=0$, $b_i=0$, and $\theta_u=-2\kappa v/r_+$. Since $\delta g_{ab}=0$ in Eq.~\eqref{eq:family}, $\delta\gamma_{ij}=\delta\theta_v=\delta\sigma_{ij}=0$, where $\sigma_{ij}$ is the outgoing shear. On the fixed foliation $v=\mathrm{const}$, the apparent-horizon cross sections $\mathcal T(v)$ lie on the local branch that approaches the RN outer horizon as $s\to0$ \cite{Hollands:2024vbe,Furugori:2025pmn}. Their displacement is $u=U(s;v,x)=s\delta U+s^2\delta^2U/2+O(s^3)$. We normalize the outgoing null normal by $\tilde k^a\tilde l_a=-1$ with $\tilde l_a=-(dv)_a$. Expanding $\tilde\theta_{\tilde k}=0$ to first order gives
\begin{equation}
 \delta\theta_v+\delta U\,\partial_u\theta_v
 +D^2\delta U=0,
\end{equation}
where $D^2$ is the Laplacian of the round background cross section. On RN, $\partial_u\theta_v=\partial_v\theta_u=-2\kappa/r_+$ and $\delta\theta_v=0$. The first-order equation therefore becomes
\begin{equation}
 \left(\frac{2\kappa}{r_+}-D^2\right)\delta U=0.
\end{equation}
The operator is strictly positive because $\kappa>0$ and $-D^2$ is nonnegative. This gives $\delta U=0$ and ensures a smooth local branch of apparent-horizon cross sections~\cite{0704.2889}. The second-order condition then becomes
\begin{equation}
 \left(\frac{2\kappa}{r_+}-D^2\right)\delta^2U
 =\delta^2\theta_v.
 \label{eq:Utwo}
\end{equation}
Since $g_{uu}=g_{ui}=0$ in Eq.~\eqref{eq:GNC}, the induced metric is $\tilde\gamma_{ij}(s,v,x)=\gamma_{ij}(s,U(s;v,x),v,x)$. Using $\delta U=0$ and $\partial_u\sqrt{\det\gamma}=\theta_u\sqrt{\det\gamma}$, the second-order area variation of the apparent-horizon cross section is
\begin{equation}
 \delta^2A_{\mathcal T}
 =\delta^2A+\int_{\mathcal C}\theta_u\delta^2U\,\dd A,
\end{equation}
where $A$ and $A_{\mathcal T}$ are the areas of $\mathcal C(v)$ and $\mathcal T(v)$ in the perturbed geometry. The integral uses the background values of $\theta_u$ and $\dd A$. Integrating Eq.~\eqref{eq:Utwo} over the compact cross section gives
\begin{equation}
 \frac{2\kappa}{r_+}
 \int_{\mathcal C}\delta^2U\,\dd A
 =\int_{\mathcal C}\delta^2\theta_v\,\dd A,
\end{equation}
since the Laplacian term integrates to zero. Using $\theta_u=-2\kappa v/r_+$ and $\partial_v\delta^2A=\int_{\mathcal C}\delta^2\theta_v\,\dd A$, we obtain~\cite{Fu:2026itf,2607.12794}
\begin{equation}
 \delta^2A_{\mathcal T}
 =\delta^2A-v\partial_v\delta^2A
 =\delta^2\int_{\mathcal C}(1-v\theta_v)\,\dd A.
 \label{eq:arearelation}
\end{equation}

\section{Dynamical entropy during scalarization}
\label{sec:entropy}

We compute the scalar canonical-energy fluxes and use the horizon flux to derive the second-order entropy law and its area interpretation.

\subsection{Canonical energy and scalar fluxes}
\label{sec:energy}

Using the covariant phase space formalism, we write the Lagrangian variation and the symplectic current as~\cite{Lee:1990nz,Iyer:1994ys}
\begin{equation}
 \delta\boldsymbol L=\boldsymbol E\delta\Phi+\dd\bTh,
 \qquad
 \bom(\delta_1\Phi,\delta_2\Phi)=\delta_1\bTh(\delta_2\Phi)
 -\delta_2\bTh(\delta_1\Phi),
 \label{eq:symplectic}
\end{equation}
Here $\boldsymbol E=0$ denotes the field equations. The symplectic potential $\bTh$ is a spacetime three-form linear in $\delta\Phi$, and $\bom$ is the symplectic current three-form. We denote two commuting first variations of the fields by $\delta_1$ and $\delta_2$, with corresponding perturbations $\delta_1\Phi$ and $\delta_2\Phi$. In Eq.~\eqref{eq:family}, $\delta g_{ab}=\delta A_a=0$, so only the scalar contributes to the canonical-energy flux. At second order, the field equations and surface charges still include metric and Maxwell perturbations. The scalar current and canonical energy are \cite{1306.6087}
\begin{equation}
 \bom_\varphi(\delta_1\varphi,\delta_2\varphi)=\frac{\bep_a}{4\pi}
 \left(\delta_1\varphi\nabla^a\delta_2\varphi-\delta_2\varphi\nabla^a\delta_1\varphi\right),
 \qquad
 \cE[\Sigma]=\int_\Sigma\bom_\varphi(\delta\varphi,\Lie_\xi\delta\varphi).
 \label{eq:canonical}
\end{equation}
Here $(\bep_a)_{bcd}=\epsilon_{abcd}$, and $\Sigma$ is an exterior spacelike hypersurface oriented to give positive scalar kinetic energy. Since $f(\varphi)F^2$ contains no derivatives of $\varphi$, the coupling affects the scalar equation~\eqref{eq:scalarmaxwell} but adds no term to the scalar current. On the horizon segment $v_1\leq v\leq v_2$, the scalar symplectic flux is expressed in terms of a nonnegative flux $\cF_H$ and a boundary term $B_H$~\cite{1306.6087}:
\begin{equation}
 \begin{aligned}
  \int_{\Hh}\bom_\varphi=\cF_H-\Delta B_H,\qquad
  \cF_H=\frac{\kappa}{2\pi}\int_{v_1}^{v_2}\dd v
  \int_{\mathcal C}\dd A\,v(\partial_v\delta\varphi)^2,\qquad
  B_H=\frac{\kappa}{4\pi}
  \int_{\mathcal C}\dd A\,v\delta\varphi\partial_v\delta\varphi.
 \end{aligned}
 \label{eq:horizonboundary}
\end{equation}
The area element $\dd A$ is evaluated on the background horizon. Fluxes are positive when they leave the exterior, and $\Delta$ denotes the final value minus the initial value, as in $\Delta B_H=B_H(v_2)-B_H(v_1)$.

At future null infinity $\mathcal I^+$, we use the retarded time $\tilde t=t-r_*$, where $\dd r_*/\dd r=N^{-1}$. The scalar perturbation has the asymptotic expansion
\begin{equation}
 \delta\varphi
 =\frac{\delta\varphi_\infty(\tilde t,x^i)}{r}
 +O(r^{-2}),
\end{equation}
where $x^i$ are angular coordinates on $S^2$ and $\delta\varphi_\infty$ is the scalar radiation amplitude. The Killing field approaches $\xi=\partial_{\tilde t}$ at $\mathcal I^+$. On the segment of $\mathcal I^+$ between $\tilde t_1$ and $\tilde t_2$, the scalar symplectic flux has the analogous decomposition \cite{1306.6087}:
\begin{equation}
 \begin{aligned}
  \int_{\mathcal I^+}\boldsymbol\omega_\varphi
  =\mathcal F_\infty-\Delta B_\infty,\qquad
  \mathcal F_\infty
  =\frac1{2\pi}\int_{\tilde t_1}^{\tilde t_2}
  \dd\tilde t\int_{S^2}\dd\Omega_2\,
  \bigl(\partial_{\tilde t}\delta\varphi_\infty\bigr)^2,\qquad
  B_\infty
  =\frac1{4\pi}\int_{S^2}\dd\Omega_2\,
  \delta\varphi_\infty\partial_{\tilde t}\delta\varphi_\infty.
 \end{aligned}
 \label{eq:infinityflux}
\end{equation}
The angular integrals use a constant-$\tilde t$ cross section $S^2$ of $\mathcal I^+$. For an exterior spacelike hypersurface ending on $\Hh$ and $\Ii$, we define the modified canonical energy by subtracting the boundary term at each end from $\cE$,
\begin{equation}
 \bar{\cE}=\cE-B_H-B_\infty.
 \label{eq:modifiedcanonicalenergy}
\end{equation}
Combining symplectic-current conservation with Eqs.~\eqref{eq:horizonboundary} and~\eqref{eq:infinityflux} gives the change in the modified canonical energy between two such hypersurfaces,
\begin{equation}
 \Delta\bar{\cE}=-\cF_H-\cF_\infty\leq0.
 \label{eq:balance}
\end{equation}
The modified canonical energy is therefore nonincreasing, but not necessarily positive \cite{Hollands:2012sf,1306.6087}.

\subsection{Dynamical entropy and the second law}

To relate the horizon flux in Eq.~\eqref{eq:horizonboundary} to the second-order area variation, we evaluate the stress tensor in Eq.~\eqref{eq:stresstensor} on any null vector $k^a$:
\begin{equation}
 T_{ab}k^ak^b
 =\frac1{4\pi}\left[(k^a\nabla_a\varphi)^2
 +f(k^aF_{ac})(k^bF_b{}^c)\right]\geq0.
 \label{eq:NEC}
\end{equation}
The Maxwell term is nonnegative because $k^aF_{ac}$ is orthogonal to the null vector $k^c$. On the RN horizon, $k^aF_{ac}$ is proportional to $k_c$. With $\delta g_{ab}=\delta A_a=0$ and $k^a$ remaining null, its component tangent to $\mathcal C$ starts at second order. This component enters the Maxwell term quadratically, so the term vanishes through second order. The scalar term gives
\begin{equation}
 k^ak^b\delta T_{ab}=0,\qquad
 k^ak^b\delta^2T_{ab}
 =\frac1{2\pi}(\partial_v\delta\varphi)^2.
 \label{eq:Ttwo}
\end{equation}
On the null hypersurface $u=0$, $k^a$ is affinely parametrized and has zero twist. Equation~\eqref{eq:einstein} puts Raychaudhuri's equation in the form
\begin{equation}
 \partial_v\theta_v
 =-\frac{\theta_v^2}{2}
  -\sigma_{ij}\sigma^{ij}
  -8\pi T_{ab}k^ak^b.
\end{equation}
With vanishing first-order expansion and shear, Eq.~\eqref{eq:Ttwo} gives the second variation
\begin{equation}
 \partial_v\delta^2\theta_v
 =-4(\partial_v\delta\varphi)^2,
 \qquad
 \partial_v^2\delta^2A
 =-4\int_{\mathcal C}
 (\partial_v\delta\varphi)^2\,\dd A.
 \label{eq:Raytwo}
\end{equation}
Substituting this result into Eq.~\eqref{eq:horizonboundary} and integrating by parts gives
\begin{equation}
 \begin{aligned}
 \cF_H
 =-\frac{\kappa}{8\pi}
 \int_{v_1}^{v_2}v\partial_v^2\delta^2A\,\dd v
 =\frac{\kappa}{8\pi}
 \Delta\left(\delta^2A
 -v\partial_v\delta^2A\right).
 \end{aligned}
 \label{eq:horizonfluxarea}
\end{equation}

We identify the entropy change corresponding to the horizon flux using the Noether-charge prescription \cite{Hollands:2024vbe},
\begin{equation}
 S=\frac{2\pi}{\kappa}
 \int_{\mathcal C}
 \left(\boldsymbol Q_\xi
 -\xi\cdot\boldsymbol B_{\Hh}\right),
 \label{eq:entropydefinition}
\end{equation}
where $\boldsymbol Q_\xi$ is the Noether charge, $\boldsymbol B_{\Hh}$ is the horizon boundary form, and $\kappa$ is the background surface gravity associated with the fixed generator in Eq.~\eqref{eq:generators}. The scalar has no separate Noether-charge contribution and affects the metric through Eq.~\eqref{eq:Ttwo}. With $\varphi=0$ on the RN background, the scalar symplectic potential vanishes. Its variation along the family in Eq.~\eqref{eq:family} gives $\xi\cdot\delta\bTh_\varphi =(\kappa v/4\pi)\delta\varphi\,\partial_v\delta\varphi\,\dd A$ on $\mathcal C$, whose integral is $B_H$. The resulting $-\Delta B_H$ in the second-order Noether identity cancels the same term in the horizon symplectic flux in Eq.~\eqref{eq:horizonboundary}. We therefore take $\boldsymbol B_{\Hh}^{\varphi}=0$ in the entropy prescription associated with the flux $\cF_H$. Following~\cite{2607.12794}, we impose $k^aA_a=k^a\delta^2A_a=0$ on $\Hh$ and set the electromagnetic horizon boundary form to zero through second order. With this choice, the electromagnetic contribution to $\delta^2S$ vanishes. The remaining gravitational two-forms on $\mathcal C$ are
\begin{equation}
 \boldsymbol Q_\xi^{\rm GR}
 =\frac{\kappa}{8\pi}\,
 k\cdot(l\cdot\bep),
 \qquad
 \xi\cdot\boldsymbol B_{\Hh}^{\rm GR}
 =\frac{\kappa v\theta_v}{8\pi}\,
 k\cdot(l\cdot\bep).
\end{equation}
Substituting these expressions into Eq.~\eqref{eq:entropydefinition}, using $k\cdot(l\cdot\bep)=\dd A$, and taking the second variation gives
\begin{equation}
 \begin{aligned}
 \delta^2S
 =\frac14\delta^2
 \int_{\mathcal C}(1-v\theta_v)\,\dd A
 =\frac14\left(\delta^2A
 -v\partial_v\delta^2A\right)
 =\frac14\delta^2A_{\mathcal T},
 \end{aligned}
 \label{eq:entropyarea}
\end{equation}
where the last equality follows from Eq.~\eqref{eq:arearelation}. Differentiating this expression and using Eq.~\eqref{eq:Raytwo} gives
\begin{equation}
 \partial_v\delta^2S
 =v\int_{\mathcal C}
 (\partial_v\delta\varphi)^2\,\dd A\geq0.
 \label{eq:entropyproduction}
\end{equation}
Thus, the dynamical entropy satisfies the second law at second order, consistent with the area-increase law for future outer trapping horizons~\cite{gr-qc/9303006,gr-qc/0207080}. We use Eqs.~\eqref{eq:horizonfluxarea} and~\eqref{eq:entropyarea} to express the horizon flux in terms of the entropy change. Substituting this expression into the flux balance law~\eqref{eq:balance} gives
\begin{equation}
 T_H\Delta\delta^2S=\cF_H,\qquad
 \Delta\bar{\cE}
 +T_H\Delta\delta^2S+\cF_\infty=0.
 \label{eq:combinedbalance}
\end{equation}
Here $T_H=\kappa/(2\pi)$ is the background Hawking temperature.

\section{Scalar instability and near-critical entropy production}
\label{sec:critical}

We use canonical energy to identify the instability and the critical mode to calculate the growth rate, entropy production, and flux fractions near the critical coupling.

\subsection{Scalar instability}

Scalar instability can be established by finding admissible initial data with negative canonical energy and arbitrarily small amplitude. Prabhu and Wald analyzed the role of positive kinetic energy in relating negative canonical energy to perturbation growth~\cite{Prabhu:2015growth}. For a real spherical harmonic $Y_{\ell m}$ normalized by $\int_{S^2}Y_{\ell m}^2\dd\Omega_2=1$, the perturbation is decomposed as
\begin{equation}
 \delta\varphi=\frac{\psi(t,r)}{r}Y_{\ell m}.
 \label{eq:scalarharmonic}
\end{equation}
Here $\psi(t,r)$ is the radial function. On the RN background, where $\varphi=0$ and $F^2=-2Q^2/r^4$, linearizing Eq.~\eqref{eq:scalarmaxwell} gives the scalar perturbation equation and the corresponding radial potential \cite{Herdeiro:2018wub,1808.02609}:
\begin{equation}
 \left(\Box+\frac{\alpha Q^2}{r^4}\right)\delta\varphi=0,
 \qquad
 V_\ell=N\left[\frac{\ell(\ell+1)}{r^2}
 +\frac{2M_0}{r^3}-\frac{(\alpha+2)Q^2}{r^4}\right].
 \label{eq:operator}
\end{equation}
Using Eq.~\eqref{eq:scalarharmonic} and the tortoise coordinate $\dd r_*/\dd r=N^{-1}$, we obtain
\begin{equation}
 \partial_t^2\psi-\partial_{r_*}^2\psi+V_\ell\psi=0.
 \label{eq:radialwave}
\end{equation}

Evaluating Eq.~\eqref{eq:canonical} on a constant-$t$ slice and using Eq.~\eqref{eq:scalarharmonic} gives
\begin{equation}
 \cE=\frac1{4\pi}\int_{-\infty}^{\infty}
 \left[(\partial_t\psi)^2-\psi\partial_t^2\psi\right]\dd r_*.
\end{equation}
With the radial operator $L_\ell=-\partial_{r_*}^2+V_\ell$, Eq.~\eqref{eq:radialwave} gives $\partial_t^2\psi=-L_\ell\psi$. Substituting this relation yields
\begin{equation}
 \cE=\frac1{4\pi}
 \left[\|\partial_t\psi\|^2+\langle\psi,L_\ell\psi\rangle\right],
 \label{eq:canonicaloperator}
\end{equation}
where $\langle a,b\rangle =\int_{-\infty}^{\infty}ab\,\dd r_*$ and $\|a\|^2=\langle a,a\rangle$. Integrating the spatial term by parts, the canonical energy reduces to
\begin{equation}
 \cE=\frac1{4\pi}\int_{-\infty}^{\infty}
 \left[(\partial_t\psi)^2+(\partial_{r_*}\psi)^2
 +V_\ell\psi^2\right]\dd r_*,
 \label{eq:reducedenergy}
\end{equation}
with vanishing boundary terms when $\psi\partial_{r_*}\psi\to0$ at both ends. Changing to $r$ and integrating by parts gives
\begin{equation}
 \cE[\psi]
 =\frac1{4\pi}\int_{r_+}^{\infty}
 \left[
 \frac{(\partial_t\psi)^2}{N}
 +N\left(\partial_r\psi-\frac{\psi}{r}\right)^2
 +\frac{\ell(\ell+1)}{r^2}\psi^2
 -\frac{\alpha Q^2}{r^4}\psi^2
 \right]\dd r,
 \label{eq:sphericalenergy}
\end{equation}
under the same regularity and falloff conditions. The first three terms are nonnegative, while the last is nonpositive for $\alpha\geq0$. For a fixed radial profile, the angular term vanishes at $\ell=0$ and is positive for $\ell>0$. Consequently, the first scalar instability occurs at $\ell=0$.

At the first critical coupling $\alpha_c$, the spherical mode at the instability threshold has zero frequency and is therefore time independent. Its positive radial profile $\delta\varphi(r)$ satisfies $\delta\varphi(r_+)=1$ and $\delta\varphi(\infty)=0$. The corresponding trial data are $\psi(0,r)=\sqrt{4\pi}\,r\delta\varphi(r)$ and $\partial_t\psi(0,r)=0$. Using $L_0\psi(0,r)=0$ and integrating Eq.~\eqref{eq:reducedenergy} by parts gives $\cE_{\alpha_c}[\psi(0,r)]=(4\pi)^{-1}[\psi\,\partial_{r_*}\psi]_{-\infty}^{\infty}=0$, since $\psi$ is bounded and $\partial_{r_*}\psi\to0$ at both ends. We keep the trial profile and the RN parameters $M_0,Q$ fixed while varying $\alpha$ to $\alpha_c+\Delta\alpha$. On RN, $\varphi=0$ and $f(0)=1$ for any $\alpha$, so only the last term in Eq.~\eqref{eq:sphericalenergy} changes, giving 
\begin{equation}
 \cE_{\alpha_c+\Delta\alpha}[\psi(0,r)]
 =-\frac{\Delta\alpha Q^2}{4\pi}
 \int_{r_+}^{\infty}
 \frac{\psi(0,r)^2}{r^4}\,\dd r<0,
 \qquad \Delta\alpha>0.
 \label{eq:energycoupling}
\end{equation}

The trial profile has finite energy but is not square-integrable with respect to $\dd r_*=\dd r/N$. We obtain compactly supported data by cutting it off smoothly at large $|r_*|$. Using $L_0\psi(0,r)=0$ at $\alpha_c$, integration by parts in Eq.~\eqref{eq:reducedenergy} shows that the energies approach Eq.~\eqref{eq:energycoupling} as we move the cutoffs to larger $|r_*|$ and widen their transition regions \cite{Volkov:1994negative}. Thus sufficiently broad cutoffs give $\cE<0$ at fixed $\Delta\alpha>0$. For these data, $\cE$ is conserved on complete constant-$t$ exterior slices. By Eqs.~\eqref{eq:radialwave} and~\eqref{eq:canonicaloperator}, the squared norm $\|\psi\|^2$ satisfies
\begin{equation}
 \begin{aligned}
 \frac{\dd^2}{\dd t^2}\|\psi\|^2
 =2\|\partial_t\psi\|^2
 -2\langle\psi,L_0\psi\rangle
 =4\|\partial_t\psi\|^2-8\pi\cE
 \geq8\pi|\cE|>0.
 \end{aligned}
 \label{eq:energygrowthcriterion}
\end{equation}
Integrating this inequality twice with $\partial_t\psi(0,r)=0$ gives
\begin{equation}
 \|\psi(t)\|^2\geq\|\psi(0)\|^2
 +4\pi|\cE|t^2,\qquad t\geq0.
 \label{eq:radialnormgrowth}
\end{equation}
The radial norm therefore grows without bound. Rescaling the initial data makes them arbitrarily small while preserving $\cE<0$, so RN is linearly unstable in this norm.

\subsection{Near-critical growth coefficient}

For the static spherical mode at $\alpha=\alpha_c$, Eq.~\eqref{eq:radialwave} reduces to
\begin{equation}
 -\frac{\dd^2\psi}{\dd r_*^2}+V_0\psi=0.
\end{equation}
Using Eq.~\eqref{eq:scalarharmonic} and $\dd/\dd r_*=N\dd/\dd r$, this equation becomes
\begin{equation}
 \frac{\dd}{\dd r}
 \left(r^2N\frac{\dd\delta\varphi}{\dd r}\right)
 +\frac{\alpha_cQ^2}{r^2}\delta\varphi=0,
 \qquad
 \delta\varphi(\infty)=0.
 \label{eq:zeromode}
\end{equation}
The horizon-regular solution is given by the Legendre function of the first kind $P_\nu$ \cite{Herdeiro:2018wub},
\begin{equation}
 \delta\varphi(r)
 =P_\nu\!\left(
 \frac{M_0-Q^2/r}{\sqrt{M_0^2-Q^2}}
 \right),
 \qquad
 \nu=\frac{\sqrt{1-4\alpha_c}-1}{2}.
 \label{eq:criticallegendre}
\end{equation}
At the horizon, $\delta\varphi(r_+)=P_\nu(1)=1$. Taking $r\to\infty$ gives the decay condition in Eq.~\eqref{eq:zeromode},
\begin{equation}
 P_\nu\!\left(
 \frac{M_0}{\sqrt{M_0^2-Q^2}}
 \right)=0.
 \label{eq:criticalcouplingcondition}
\end{equation}
The root corresponding to a scalar profile that remains positive outside the horizon determines $\alpha_c$.

We keep the nonextremal RN geometry fixed and set $\Delta\alpha=\alpha-\alpha_c>0$ near the critical coupling. For the square-integrable spherical initial data constructed above, Eq.~\eqref{eq:canonicaloperator} implies
\begin{equation}
\cE<0
 \quad\Longrightarrow\quad
 \langle\psi,L_0\psi\rangle
 =4\pi\cE-\|\partial_t\psi\|^2<0.
 \label{eq:negativeenergy}
\end{equation}
The real, bounded potential $V_0$ makes $L_0$ self-adjoint on the domain of square-integrable radial functions whose first and second derivatives with respect to $r_*$ are also square-integrable. Equation~\eqref{eq:negativeenergy} gives a negative Rayleigh quotient, so the Rayleigh--Ritz principle guarantees that $L_0$ has spectrum below zero \cite{Seifert:2007variational}. Since $V_0$ tends to zero at both radial ends, the negative spectrum consists of discrete eigenvalues. Writing the lowest eigenvalue as $-\Gamma^2$, we choose its square-integrable radial profile $p$ to be positive, with
\begin{equation}
 L_0p=-\Gamma^2p,\qquad \Gamma>0.
\end{equation}
At $\alpha=\alpha_c$, the static profile $\delta\varphi(r)$ satisfying Eq.~\eqref{eq:zeromode} has the asymptotic form
\begin{equation}
 \delta\varphi=r_\infty/r+O(r^{-2}),
 \label{eq:criticalfalloff}
\end{equation}
We denote the coefficient of the leading $1/r$ term in the critical static profile by $r_\infty$.

For the eigenvalue $-\Gamma^2$, Eq.~\eqref{eq:radialwave} gives $\partial_t^2\psi=\Gamma^2\psi$ and hence time dependence $e^{\pm\Gamma t}$ \cite{1808.02609}. The growing component is
\begin{equation}
 \delta\varphi(t,r)=b e^{\Gamma t}p(r)/r,
 \label{eq:unstablemode}
\end{equation}
Here $\Gamma>0$ is the growth rate and $b$ sets the overall scalar amplitude. Substituting this mode and the decomposition~\eqref{eq:scalarharmonic} into Eq.~\eqref{eq:radialwave} gives
\begin{equation}
 -\frac{\dd^2p}{\dd r_*^2}
 +\left[
 V_0(r;\alpha_c)
 -\Delta\alpha\,\frac{NQ^2}{r^4}
 \right]p
 =-\Gamma^2p.
 \label{eq:matchingoperators}
\end{equation}

We require horizon regularity and decay at spatial infinity, with $\lim_{r_*\to-\infty}e^{-\Gamma r_*}p=r_+$. Appendix~\ref{app:tailamplitude} gives the resulting near-critical forms
\begin{equation}
 \begin{aligned}
 p=e^{\Gamma r_*}\left[r_++O(\Gamma)\right],
 &&r_*\to-\infty,\qquad
 p=e^{-\Gamma r_*}
 \left[r_\infty+
 O\!\left(\Gamma|\ln(M_0\Gamma)|\right)\right],
 &&r_*\to+\infty.
 \end{aligned}
 \label{eq:tails}
\end{equation}
These estimates hold as $\Gamma\to0^+$ on the fixed nonextremal background, for $0<r-r_+\leq M_0^2\Gamma$ near the horizon and $\Gamma r\geq1$ at infinity. The same appendix derives the radial identity
\begin{equation}
 \Delta\alpha\int_{-\infty}^{\infty}
 \frac{NQ^2}{r^3}\delta\varphi p\,\dd r_*
 =\Gamma^2\int_{-\infty}^{\infty}
 r\delta\varphi p\,\dd r_*.
 \label{eq:Wronskian}
\end{equation}
Its two integrals give the near-critical growth law
\begin{equation}
 \Gamma=C\Delta\alpha
 +O\!\left((\Delta\alpha)^2|\ln\Delta\alpha|\right),
 \qquad
 C=\frac{Q^2\displaystyle\int_{r_+}^{\infty}
 (\delta\varphi)^2r^{-2}\,\dd r}
 {r_+^2+r_\infty^2}>0.
 \label{eq:criticalgrowth}
\end{equation}
Keeping the critical trial profile $\psi(0,r)$ fixed, Eq.~\eqref{eq:energycoupling} and this growth law give the canonical-energy interpretation of $C$:
\begin{equation}
 C=-\frac{1}{r_+^2+r_\infty^2}
 \left.
 \frac{\partial\cE_\alpha[\psi(0,r)]}
 {\partial\alpha}
 \right|_{\alpha=\alpha_c}.
 \label{eq:energygrowthrelation}
\end{equation}
Here $r_+^2$ and $r_\infty^2$ represent the contributions from the horizon and spatial infinity, respectively. The eigenvalue $-\Gamma^2$ thus approaches zero quadratically in $\Delta\alpha$, as also found near a zero-energy resonance for one-dimensional models with compactly supported potentials~\cite{Golovaty:2021threshold}. The sum of the squared endpoint amplitudes also enters the asymptotically flat growth-rate calculation for radial perturbations of scalarized equilibria near tricriticality~\cite{Yang:2026tricritical}.

For the numerical results we set $M_0=1$ and write $q=|Q|/M_0$, $\eta=\Delta\alpha/\alpha_c$, and $R_\Gamma=\Gamma/(C\Delta\alpha)$. For $q=0.30$, $0.70$, and $0.90$, the critical couplings in Table~\ref{tab:onsets} agree with the numerical results of~\cite{1808.02609}. To test Eq.~\eqref{eq:criticalgrowth}, we independently solve the unstable-mode problem by the methods in Appendix~\ref{app:numericalmethods}. Table~\ref{tab:onsets} shows that $|R_\Gamma-1|$ decreases as $\eta\to0$, supporting the leading growth law and its coefficient $C$. At $\eta=10^{-4}$, the convergence checks in Table~\ref{tab:growthconvergence} change $\Gamma$ by less than $2\times10^{-10}$ in relative terms, much less than $|R_\Gamma-1|$. 

\begin{table}[htbp]
 \centering
 \begin{tabular}{ccccc}
 \toprule
 $q$ & $\alpha_c$ & $M_0C$ & $R_\Gamma(10^{-3})$ & $R_\Gamma(10^{-4})$\\
 \midrule
 0.30 & 60.69876961 & 0.002341775 & 0.998289 & 0.999793\\
 0.50 & 19.49855380 & 0.007475273 & 0.998298 & 0.999794\\
 0.70 &  8.01897047 & 0.018868926 & 0.998342 & 0.999801\\
 0.90 &  2.99454113 & 0.051432621 & 0.998586 & 0.999834\\
 0.99 &  1.14056515 & 0.097047534 & 0.999394 & 0.999933\\
 \bottomrule
 \end{tabular}
 \caption{Critical coupling for the first unstable mode, growth coefficient, and independent eigenvalue checks for $f=e^{\alpha\varphi^2}$. The last two columns give $R_\Gamma(\eta)$ at $\eta=10^{-3}$ and $10^{-4}$, respectively.}
 \label{tab:onsets}
\end{table}

\begin{table}[htbp]
 \centering
 \begin{tabular}{ccccc}
 \toprule
 $q$ & $M_0\Gamma$ & Tolerance check & Boundary check & Combined check\\
 \midrule
 0.30 & $1.4211337\times10^{-5}$ & $2.5\times10^{-12}$ & $1.6\times10^{-11}$ & $7.5\times10^{-12}$\\
 0.50 & $1.4572704\times10^{-5}$ & $1.5\times10^{-11}$ & $1.6\times10^{-11}$ & $1.8\times10^{-11}$\\
 0.70 & $1.5127927\times10^{-5}$ & $7.5\times10^{-12}$ & $1.4\times10^{-11}$ & $8.5\times10^{-12}$\\
 0.90 & $1.5399160\times10^{-5}$ & $3.8\times10^{-11}$ & $2.2\times10^{-12}$ & $4.1\times10^{-11}$\\
 0.99 & $1.1068163\times10^{-5}$ & $3.6\times10^{-11}$ & $1.5\times10^{-10}$ & $2.0\times10^{-11}$\\
 \bottomrule
 \end{tabular}
 \caption{Numerical stability of the unstable growth rate at $\eta=10^{-4}$. The last three columns show the relative changes in $\Gamma$ when increasing the integration accuracy, changing the integration boundaries and matching radius, and applying both changes, respectively. The critical coupling $\alpha_c$ is kept fixed.}
 \label{tab:growthconvergence}
\end{table}

\FloatBarrier

\subsection{Entropy production by the growing mode}

To express Eq.~\eqref{eq:entropyproduction} in background Killing time, we set $\partial_\tau=\xi^a\nabla_a=\kappa v\partial_v$ on the horizon, so that $v=v_0e^{\kappa\tau}$ with $v_0>0$. The rate becomes
\begin{equation}
 \frac{\dd}{\dd\tau}\delta^2S
 =\frac1\kappa\int_{\mathcal C}
 (\partial_\tau\delta\varphi)^2\,\dd A\geq0.
 \label{eq:entropykilling}
\end{equation}
Writing $\tau=t+r_*$ in Eq.~\eqref{eq:unstablemode} gives $\delta\varphi=b e^{\Gamma\tau}[e^{-\Gamma r_*}p(r)/r]$. The horizon normalization sets the bracket to one as $r\to r_+$ at fixed $\tau$, so on the future horizon we have
\begin{equation}
 \delta\varphi=b e^{\Gamma\tau},
 \label{eq:horizonscalarmode}
\end{equation}
where $b$ is the horizon amplitude at $\tau=0$. Substituting $\partial_\tau\delta\varphi=\Gamma\delta\varphi$ into Eq.~\eqref{eq:entropykilling} and using spherical symmetry and $\int_{\mathcal C}\dd A=4\pi r_+^2$ gives
\begin{align}
 \frac{\dd}{\dd\tau}\delta^2S
 &=\frac{4\pi r_+^2\Gamma^2}{\kappa}(\delta\varphi)^2,
 \label{eq:entropytime}\\
 \Delta\delta^2S
 &=\int_{\tau_1}^{\tau_2}
 \frac{\dd}{\dd\tau}\delta^2S\,\dd\tau
 =\frac{2\pi r_+^2\Gamma b^2}{\kappa}
 \left(e^{2\Gamma\tau_2}-e^{2\Gamma\tau_1}\right).
 \label{eq:entropygrowth}
\end{align}
Using the growth law~\eqref{eq:criticalgrowth}, we obtain the near-critical rate
\begin{equation}
 \frac{\dd}{\dd\tau}\delta^2S
 =\frac{4\pi r_+^2C^2}{\kappa}(\Delta\alpha)^2(\delta\varphi)^2
 +O\!\left((\Delta\alpha)^3|\ln\Delta\alpha|\right)
 (\delta\varphi)^2.
 \label{eq:nearcriticalentropy}
\end{equation}
The leading coefficient follows from $C$ and the background horizon quantities without explicitly solving for the time-dependent second-order metric. At fixed horizon amplitude, the entropy-production rate vanishes quadratically as $\alpha\to\alpha_c^+$. To compare rates across $q$ at fixed $\eta$ and horizon amplitude, we remove the overall mass scale by normalizing the entropy variation by $S_0=\pi r_+^2$ and using the time $\tau/M_0$. With $\Delta\alpha=\alpha_c\eta$, the rate becomes
\begin{equation}
 \frac{\dd}{\dd(\tau/M_0)}
 \left(\frac{\delta^2S}{S_0}\right)
 =\frac{4(M_0\alpha_c C)^2}{M_0\kappa}
 \eta^2(\delta\varphi)^2
 +O\!\left(\eta^3|\ln\eta|\right)
 (\delta\varphi)^2.
 \label{eq:normalizedentropyproduction}
\end{equation}
\begin{figure}[htbp]
 \centering
 \includegraphics[width=0.95\linewidth]{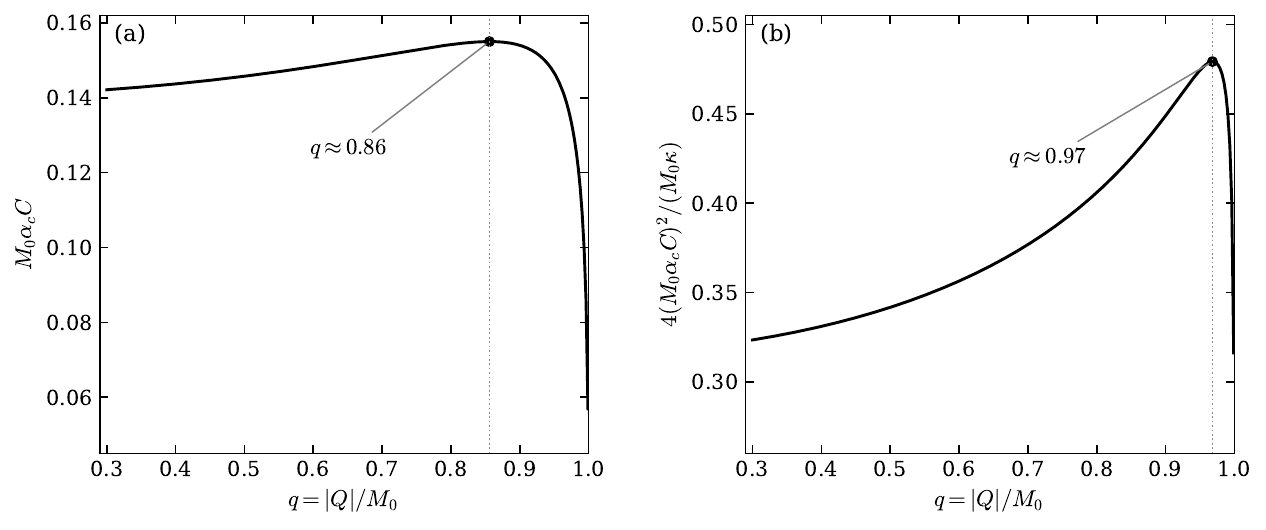}
 \caption{Charge dependence of (a) the leading coefficient $M_0\alpha_c C$ of the dimensionless scalar growth rate and (b) the leading coefficient $4(M_0\alpha_c C)^2/(M_0\kappa)$ of the normalized entropy-production rate, at fixed $\eta$ and horizon scalar amplitude. The curves are calculated from the critical scalar perturbation.}
 \label{fig:chargegrowthentropy}
\end{figure}

We use the $1/r$ coefficient in Eq.~\eqref{eq:unstablemode} at fixed retarded time $\tilde t=t-r_*$ to relate the entropy increase to the scalar energy radiated to infinity. As $\Delta\alpha\to0^+$, the matching calculation in Appendix~\ref{app:tailamplitude} gives the radiation amplitude
\begin{equation}
 \delta\varphi_\infty(\tilde t)
 =br_\infty e^{\Gamma\tilde t}
 \left[
 1+O\!\left(M_0\Gamma|\ln(M_0\Gamma)|\right)
 \right].
 \label{eq:growingradiationamplitude}
\end{equation}
Since $\tau$ and $\tilde t$ have the same Killing normalization, we compare equal intervals with origins chosen so that $\tilde t_i=\tau_i$ for $i=1,2$. Substituting the horizon profile and radiation amplitude into Eqs.~\eqref{eq:horizonboundary} and~\eqref{eq:infinityflux}, respectively, gives
\begin{equation}
 \begin{aligned}
 \cF_H
 =r_+^2\Gamma b^2
 \left(e^{2\Gamma\tau_2}-e^{2\Gamma\tau_1}\right),\qquad
 \cF_\infty
 =r_\infty^2\Gamma b^2
 \left(e^{2\Gamma\tau_2}-e^{2\Gamma\tau_1}\right)
 \left[
 1+O\!\left(M_0\Gamma|\ln(M_0\Gamma)|\right)
 \right].
 \end{aligned}
 \label{eq:growingfluxes}
\end{equation}
Their common time dependence gives the near-critical flux ratios
\begin{equation}
 \begin{aligned}
 \frac{\cF_\infty}{\cF_H}
 &=\frac{r_\infty^2}{r_+^2}
 +O\!\left(M_0\Gamma|\ln(M_0\Gamma)|\right),\\
 \frac{\cF_H}{\cF_H+\cF_\infty}
 &=\frac{r_+^2}{r_+^2+r_\infty^2}
 +O\!\left(M_0\Gamma|\ln(M_0\Gamma)|\right),\\
 \frac{\cF_\infty}{\cF_H+\cF_\infty}
 &=\frac{r_\infty^2}{r_+^2+r_\infty^2}
 +O\!\left(M_0\Gamma|\ln(M_0\Gamma)|\right).
 \end{aligned}
 \label{eq:fluxpartition}
\end{equation}
The denominator $r_+^2+r_\infty^2$ in Eq.~\eqref{eq:criticalgrowth} also determines these flux fractions. Combining these ratios with Eq.~\eqref{eq:combinedbalance} gives
\begin{equation}
 \cF_\infty
 =\left[\frac{r_\infty^2}{r_+^2}
 +O\!\left(M_0\Gamma|\ln(M_0\Gamma)|\right)\right]
 T_H\Delta\delta^2S.
 \label{eq:radiationentropy}
\end{equation}
Table~\ref{tab:fluxpartition} lists the corresponding flux fractions for the sampled charge ratios.

\begin{table}[htbp]
 \centering
 \begin{tabular}{ccc}
 \toprule
 $q$ & Horizon (\%) & Infinity (\%)\\
 \midrule
 0.30 & 72.6 & 27.4\\
 0.50 & 73.9 & 26.1\\
 0.70 & 76.6 & 23.4\\
 0.90 & 83.2 & 16.8\\
 0.99 & 93.9 &  6.1\\
 \bottomrule
 \end{tabular}
 \caption{Near-critical partition of the scalar energy flux between the horizon and future null infinity for different charge ratios, calculated from the critical scalar perturbation.}
 \label{tab:fluxpartition}
\end{table}

The horizon flux fraction rises from $72.6\%$ at $q=0.3$ to $93.9\%$ at $q=0.99$. As Eq.~\eqref{eq:growingfluxes} shows, the absorbed energy depends on the growth rate. For example, at $\eta=10^{-4}$, $M_0\Gamma$ falls from $1.54\times10^{-5}$ at $q=0.90$ to $1.11\times10^{-5}$ at $q=0.99$ as the horizon fraction rises, by Tables~\ref{tab:growthconvergence} and~\ref{tab:fluxpartition}.

\begin{figure}[!htbp]
 \centering
 \includegraphics[width=0.50\linewidth]
 {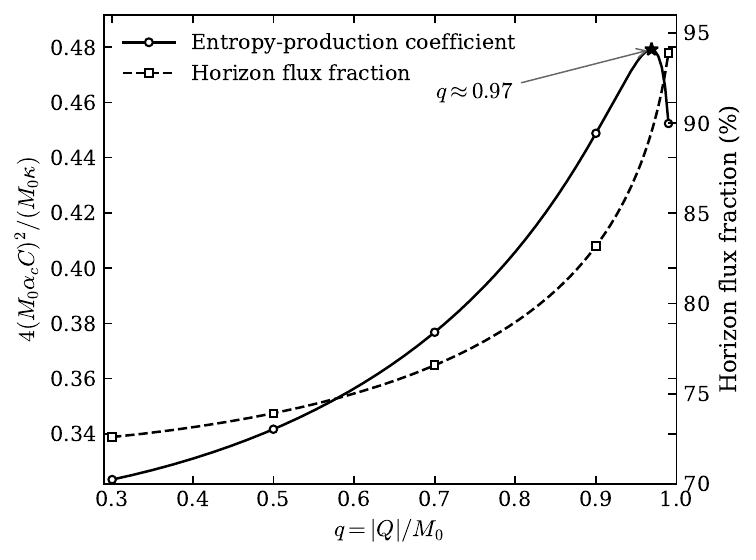}
 \caption{Charge dependence of the normalized entropy-production coefficient $4(M_0\alpha_c C)^2/(M_0\kappa)$ (solid line, left axis) and the horizon fraction $\cF_H/(\cF_H+\cF_\infty)$ of the total scalar energy flux (dashed line, right axis). Both are calculated from the critical scalar mode; symbols mark the charge ratios in Table~\ref{tab:fluxpartition}.}
 \label{fig:entropyfluxcomparison}
\end{figure}

At fixed horizon amplitude, the absorbed power per unit horizon area scales as $\Gamma^2$ by Eq.~\eqref{eq:horizonboundary}, and the entropy gained per unit absorbed energy is $1/T_H$ by Eq.~\eqref{eq:combinedbalance}. Together these factors give the $\Gamma^2/\kappa$ dependence of the normalized rate. With $M_0$, $\eta$, and the horizon amplitude fixed, the leading growth rate peaks near $q=0.86$ and the leading normalized entropy-production rate peaks near $q=0.97$ in Fig.~\ref{fig:chargegrowthentropy}. As shown in Fig.~\ref{fig:entropyfluxcomparison}, the normalized rate falls beyond the latter peak while the horizon flux fraction continues to rise. Slower growth then reduces the rate more than the lower temperature raises it. A larger horizon flux fraction therefore does not necessarily imply a higher normalized entropy-production rate.

\FloatBarrier

\section{Near-critical dynamics and stationary scalarization}
\label{sec:nonlinear}

For the scalarized branch associated with the first spherical instability, we compute the entropy difference from RN at equal ADM mass and charge. The ADM mass expansion relates its leading term to the growth rate and dynamical entropy production.

\subsection{Stationary entropy near the bifurcation}

We use the spherical ansatz for stationary scalarized black holes \cite{Herdeiro:2018wub,Fernandes:2019rez},
\begin{equation}
 \dd s^2=-Ne^{-2\zeta}\dd t^2+N^{-1}\dd r^2+r^2\dd\Omega_2^2,
 \qquad N=1-\frac{2m(r)}r,
 \label{eq:staticansatz}
\end{equation}
Here $m(r)$ is the mass function and $\zeta(r)$ accounts for the scalar backreaction, with $\zeta(\infty)=0$ fixing the time normalization. At $\varphi=0$, $m(r)=M_0-Q^2/(2r)$ and $\zeta(r)=0$ recover RN. Applying Eqs.~\eqref{eq:einstein} and~\eqref{eq:scalarmaxwell} to this ansatz and eliminating the electric field by Maxwell's equation gives
\begin{equation}
 \begin{aligned}
  \frac{\dd m}{\dd r}
  =\frac12r^2N\left(\frac{\dd\varphi}{\dd r}\right)^2
  +\frac{Q^2}{2r^2f},\qquad
  \frac{\dd\zeta}{\dd r}
  =-r\left(\frac{\dd\varphi}{\dd r}\right)^2,\qquad
  \frac{\dd}{\dd r}\left(e^{-\zeta}r^2N
  \frac{\dd\varphi}{\dd r}\right)
  =-\frac{e^{-\zeta}Q^2}{2r^2f^2}
  \frac{\dd f}{\dd\varphi}.
 \end{aligned}
 \label{eq:staticodes}
\end{equation}
At the horizon radius $r_h$, regularity requires $m(r_h)=r_h/2$, while at infinity $m$ tends to the ADM mass $M_{\rm sc}$ and $\varphi\to0$. The scalarized black hole has Hawking temperature, area entropy, and electric potential difference
\begin{equation}
 T_{\rm sc}=\frac{e^{-\zeta_h}}{4\pi r_h}
 \left(1-\frac{Q^2}{r_h^2f_h}\right),\qquad
 S_{\rm sc}=\pi r_h^2,\qquad
 \Phi_H^{\rm sc}=Q\int_{r_h}^{\infty}
 \frac{e^{-\zeta}}{r^2f}\,\dd r.
 \label{eq:thermodynamics}
\end{equation}
We write $\varphi_h\equiv\varphi(r_h)$, $\zeta_h=\zeta(r_h)$, and $f_h=f(\varphi_h)$. The subscript $0$ on mass, temperature, and entropy refers to the RN solution at the bifurcation. At fixed $\alpha$ and $\varphi(\infty)=0$, the stationary first law is $\dd M_{\rm sc}=T_{\rm sc}\dd S_{\rm sc}+\Phi_H^{\rm sc}\dd Q$, with no additional scalar term \cite{hep-th/9607108}. RN obeys the same law with its own thermodynamic quantities, and its horizon potential generally differs at the same $Q$.

At fixed $Q$ and $\alpha$, we assume a smooth nonextremal scalarized branch with local coordinate $\varphi_h$, which vanishes at the RN bifurcation. The branch is a curve in the space of equilibrium black-hole solutions, with each $\varphi_h$ specifying the radius and thermodynamic quantities of one solution. Smoothness and the symmetry $\varphi\to-\varphi$ give even-power Taylor expansions about $\varphi_h=0$,
\begin{align}
 M_{\rm sc}&=M_0+M_2[\varphi_h]^2+M_4[\varphi_h]^4+O([\varphi_h]^6),
 \nonumber\\
 T_{\rm sc}&=T_0+T_2[\varphi_h]^2+O([\varphi_h]^4),\nonumber\\
 S_{\rm sc}&=S_0+S_2[\varphi_h]^2+S_4[\varphi_h]^4
 +O([\varphi_h]^6).
 \label{eq:branchseries}
\end{align}
The subscripts $2$ and $4$ denote the corresponding Taylor coefficients. Along this equilibrium branch, the fixed-charge first law reads $\dd M_{\rm sc}/\dd\varphi_h =T_{\rm sc}\dd S_{\rm sc}/\dd\varphi_h$. Substituting these expansions and comparing terms proportional to $\varphi_h$ and $[\varphi_h]^3$ gives 
\begin{equation}
 M_2=T_0S_2,\qquad
 4M_4=4T_0S_4+2T_2S_2.
 \label{eq:branchcoefficients}
\end{equation}

We compare each scalarized solution with an RN black hole of mass $M_{\rm RN}=M_{\rm sc}$ and charge $Q$, whose entropy is $S_{\rm RN}$. The reference solution at the bifurcation has entropy $S_0$, radius $r_0=r_+(M_0,Q)$, and surface gravity $\kappa_0=2\pi T_0$. Taking the RN limit of Eq.~\eqref{eq:thermodynamics} gives $T_{\rm RN}=(r_+^2-Q^2)/(4\pi r_+^3)$, with $r_+=M_{\rm RN}+\sqrt{M_{\rm RN}^2-Q^2}$ from Eq.~\eqref{eq:RN}. Differentiating at fixed $Q$ and evaluating at $M_{\rm RN}=M_0$ gives
\begin{equation}
 \frac{\dd T_{\rm RN}}{\dd M_{\rm RN}}
 =\frac{3Q^2-r_0^2}
 {4\pi r_0^3\sqrt{M_0^2-Q^2}}.
 \label{eq:RNtemperaturederivative}
\end{equation}
The first law of thermodynamics for RN black holes at fixed charge gives $\dd S_{\rm RN}/\dd M_{\rm RN}=1/T_{\rm RN}$. Differentiating once more yields $\dd^2S_{\rm RN}/\dd M_{\rm RN}^2 =-T_{\rm RN}^{-2}\dd T_{\rm RN}/\dd M_{\rm RN}$. These derivatives give the Taylor expansion about $M_{\rm RN}=M_0$, where $T_{\rm RN}(M_0,Q)=T_0$ and $S_{\rm RN}(M_0,Q)=S_0$,
\begin{equation}
 \begin{aligned}
 S_{\rm RN}
 ={}&S_0+\frac{M_{\rm sc}-M_0}{T_0}
 -\frac{1}{2T_0^2}
 \frac{\dd T_{\rm RN}}{\dd M_{\rm RN}}
 (M_{\rm sc}-M_0)^2
 +O((M_{\rm sc}-M_0)^3).
 \end{aligned}
\end{equation}
After substitution of the mass expansion in Eq.~\eqref{eq:branchseries} and use of Eqs.~\eqref{eq:branchcoefficients} and~\eqref{eq:RNtemperaturederivative}, the quadratic entropy difference vanishes and the fourth-order mass coefficient $M_4$ cancels, leaving
\begin{equation}
 \begin{gathered}
  S_{\rm sc}-S_{\rm RN}
  =c_4[\varphi_h]^4+O([\varphi_h]^6),\qquad
  c_4=\frac{M_2}{2T_0^2}
  \left(M_2\frac{\dd T_{\rm RN}}{\dd M_{\rm RN}}-T_2\right).
 \end{gathered}
 \label{eq:quartic}
\end{equation}
For $f=e^{\alpha\varphi^2}$ at fixed $Q$ and $\alpha=\alpha_c$, Appendix~\ref{app:branchresponse} gives
\begin{equation}
 c_4=\frac{\pi J}{2\kappa_0}>0,
 \label{eq:quarticpositive}
\end{equation}
where
\begin{equation}
 J=\int_{r_0}^{\infty}\left[
 \frac{\alpha_c^2Q^2}{r^2}(\varphi_1)^4
 -2r^3N_0\varphi_1
 \left(\frac{\dd\varphi_1}{\dd r}\right)^3
 \right]\dd r.
 \label{eq:quarticintegral}
\end{equation}
At the bifurcation, $N_0$ is the RN metric function, and $\varphi_1(r)$ is the leading stationary scalar profile in $\varphi(r)=\varphi_h\varphi_1(r)+O(\varphi_h^3)$. Since $\varphi_h=\varphi(r_h)$ and $r_h\to r_0$ at the bifurcation, the profile satisfies $\varphi_1(r_0)=1$. At first order in $\varphi_h$, the stationary scalar equation in Eq.~\eqref{eq:staticodes} reduces to the zero-mode equation~\eqref{eq:zeromode}, written there for the static perturbation $\delta\varphi(r)$. Both profiles are regular at the horizon $r_0=r_+$, decay at infinity, and are normalized to unity at the horizon. Thus $\varphi_1(r)=\delta\varphi(r)$ on the critical RN background.

For the first spherical critical mode, $J>0$. Thus, for small nonzero $\varphi_h$, the scalarized solution has larger entropy than RN at equal mass and charge, as found numerically in~\cite{Herdeiro:2018wub,Fernandes:2019rez}. This stationary comparison is independent of the dynamical second law.

\begin{table}[htbp]
 \centering
 \begin{tabular}{cccc}
 \toprule
 $q$ & $r_2/M_0$ & $M_2/M_0$ & $c_4/M_0^2$\\
 \midrule
 0.30 & $-33.601439$ & $-16.404671$ & 163.325380\\
 0.50 & $-10.350306$ & $ -4.803594$ &  49.705110\\
 0.70 & $ -3.943842$ & $ -1.643076$ &  18.715328\\
 0.90 & $ -1.264059$ & $ -0.383728$ &   6.255279\\
 0.99 & $ -0.407098$ & $ -0.050329$ &   3.097004\\
 \bottomrule
 \end{tabular}
 \caption{Quadratic expansion coefficients of the horizon radius and ADM mass, and the quartic entropy-difference coefficient, calculated from the critical scalar perturbation at fixed $Q$ and $\alpha=\alpha_c(q)$. Here $q=|Q|/M_0$, and we set $M_0=1$ for the numerical calculations.}
 \label{tab:quartic}
\end{table}
\FloatBarrier

The independent stationary calculation described in Appendix~\ref{app:numericalmethods} gives $c_4/M_0^2=163.32536$, $18.715328$, and $3.097004$ for $q=0.3,0.7,0.99$, respectively. These values agree with the analytical results in Table~\ref{tab:quartic} to within a relative deviation of $2\times10^{-7}$, confirming the predicted quartic entropy coefficient.

\subsection{Growth rate and stationary entropy difference}
\label{sec:criticalconnection}

In the preceding subsection, $Q$ and $\alpha$ are fixed and $r_h$ varies. To relate the dynamical and stationary results through the fixed-area ADM mass functional, we now fix $r_h=r_0$ and $Q$ and vary $\alpha$ near $\alpha_c$. For spherical, time-symmetric data at a given $\alpha$, the Hamiltonian constraint determines $m(r)$ from $\varphi(r)$ and $m(r_0)=r_0/2$. This defines the ADM mass functional $\mathcal M[\varphi]=m(\infty)$, which equals $M_{\rm sc}$ on each stationary scalarized solution. At $\alpha=\alpha_c$, we expand $\mathcal M[\varphi]$ along the trial family $\varphi(r)=\varphi(r_0)\varphi_1(r)$ to obtain
\begin{equation}
 \mathcal M
 =M_0+\mathcal M_2[\varphi(r_0)]^2
 +\mathcal M_4[\varphi(r_0)]^4
 +O([\varphi(r_0)]^6).
\end{equation}
Here $\mathcal M_2$ and $\mathcal M_4$ are fixed-area coefficients, whereas $M_2$ and $M_4$ in Eq.~\eqref{eq:branchseries} allow $r_h$ to vary. Appendix~\ref{app:constrainedmass} gives
\begin{equation}
 \mathcal M_2
 =\frac12\int_{r_0}^{\infty}\left[
 r^2N_0\left(\frac{\dd\varphi_1}{\dd r}\right)^2
 -\frac{\alpha_cQ^2}{r^2}\varphi_1^2
 \right]\dd r=0
 \label{eq:massquadratic}
\end{equation}
and
\begin{equation}
 \mathcal M_4
 =\frac14\int_{r_0}^{\infty}\left[
 \frac{\alpha_c^2Q^2}{r^2}\varphi_1^4
 -2r^3N_0\varphi_1
 \left(\frac{\dd\varphi_1}{\dd r}\right)^3
 \right]\dd r=\frac{J}{4}.
 \label{eq:massquartic}
\end{equation}
The integral $J$ is defined in Eq.~\eqref{eq:quarticintegral}. For $\alpha=\alpha_c+\Delta\alpha$ and $\Delta\alpha=O([\varphi(r_0)]^2)$, the mass expansion gives
\begin{equation}
 \mathcal M-M_0
 =-\frac{C(r_0^2+r_\infty^2)}{2}
 \Delta\alpha[\varphi(r_0)]^2
 +\frac J4[\varphi(r_0)]^4
 +O([\varphi(r_0)]^6).
 \label{eq:massnormalform_main}
\end{equation}
Landau theory has been used to describe black-hole scalarization~\cite{Khalil:2019scalarization,Yang:2026tricritical}. Here the ADM mass at fixed horizon area and electric charge has a Landau-type expansion, with $\varphi(r_0)$ as the order parameter and $\Delta\alpha$ as the control parameter.

Stationary solutions extremize $\mathcal M$ at fixed $r_0$, $Q$, and $\alpha$. We assume that the corrections to the critical radial profile can be determined as smooth functions of the horizon amplitude $\varphi(r_0)$ and the coupling shift $\Delta\alpha$. Setting the derivative of the mass expansion~\eqref{eq:massnormalform_main} with respect to $\varphi(r_0)$ to zero then gives the nonzero branch
\begin{equation}
 [\varphi(r_0)]^2
 =\frac{C(r_0^2+r_\infty^2)}{J}
 \Delta\alpha+O((\Delta\alpha)^2).
 \label{eq:stationary_amplitude}
\end{equation}
For $J>0$, the stationary amplitude obeys $|\varphi(r_0)|\propto(\Delta\alpha)^{1/2}$ as $\Delta\alpha\to0^+$, consistent with the mean-field scaling of continuous EMS scalarization~\cite{Khalil:2019scalarization,Li:2026critical,Yang:2026tricritical}. On the reference RN background, $r_0=r_+$ and $T_0=T_H$.

The Landau-type expansion also determines the behavior of the thermodynamic response functions at the bifurcation. At fixed $Q$ and $\alpha$, eliminating $\varphi_h$ from Eqs.~\eqref{eq:branchseries} and~\eqref{eq:quartic} and using Eq.~\eqref{eq:quarticpositive} gives
\begin{equation}
 S_{\rm sc}-S_{\rm RN}
 =\frac{J}{4T_0M_2^2}(M-M_0)^2
 +O((M-M_0)^3).
 \label{eq:landau_entropy_mass}
\end{equation}
Here $M$ is the common ADM mass of the scalarized and RN solutions. This shows that both the entropy $S$ and its first derivative with respect to $M$ are continuous across the bifurcation. By the first law, $(\partial S/\partial M)_{Q,\alpha}=1/T$, the temperature is also continuous at the bifurcation. The second derivatives of the entropy, however, differ by a finite amount,
\begin{equation}
 \left.
 \frac{\partial^2(S_{\rm sc}-S_{\rm RN})}{\partial M^2}
 \right|_{M=M_0}
 =\frac{J}{2T_0M_2^2}>0,
 \label{eq:landau_entropy_curvature}
\end{equation}
where the derivatives at $M=M_0$ are understood as limits along the respective branches. Defining the heat capacity at fixed $Q$ and $\alpha$ by $C_Q=(\partial M/\partial T)_{Q,\alpha}$, the first law gives $(\partial^2 S/\partial M^2)_{Q,\alpha}=-1/(T^2C_Q)$. Since both branches have temperature $T_0$ at the bifurcation, Eq.~\eqref{eq:landau_entropy_curvature} yields
\begin{equation}
 \left.
 \left(\frac{1}{C_Q^{\rm sc}}
 -\frac{1}{C_Q^{\rm RN}}\right)
 \right|_{M=M_0}
 =-\frac{T_0J}{2M_2^2}<0.
 \label{eq:landau_heat_capacity}
\end{equation}
Here $C^{\rm sc}_Q$ and $C^{\rm RN}_Q$ denote the heat capacities of the scalarized and RN black holes, respectively, at fixed $Q$ and $\alpha$. The continuity of the entropy and temperature and the finite jump in the inverse heat capacity are characteristic of a Landau-type continuous phase transition in the microcanonical description. Equation~\eqref{eq:landau_heat_capacity} relates this jump directly to the quartic coefficient $J/4$ of the Landau-type mass functional, complementing previous studies of the heat capacity of scalarized black holes~\cite{Santos:2022quasibald}.

Along the trial family $\varphi(r)=\varphi(r_0)\varphi_1(r)$, the quadratic term in Eq.~\eqref{eq:massnormalform_main} gives a leading-order curvature of $-C(r_0^2+r_\infty^2)\Delta\alpha$ at the RN solution. Combining this with the growth law~\eqref{eq:criticalgrowth} gives
\begin{equation}
 \Gamma
 =-\frac{1}{r_0^2+r_\infty^2}
 \left.
 \frac{\partial^2\mathcal M}{\partial[\varphi(r_0)]^2}
 \right|_{\varphi(r_0)=0}
 +O\!\left((\Delta\alpha)^2|\ln\Delta\alpha|\right).
 \label{eq:landau_growth}
\end{equation}

For $\alpha$ just above $\alpha_c$, the second derivative of $\mathcal M$ with respect to $\varphi(r_0)$ at the RN solution sets the leading-order growth rate of its first spherical instability.

We evaluate $\Gamma$ on the reference RN solution of mass $M_0$ and $\varphi(r_0)$ on the scalarized solution at the same coupling $\alpha$, horizon radius $r_0$, and charge $Q$. Substituting the stationary amplitude~\eqref{eq:stationary_amplitude} into the mass expansion~\eqref{eq:massnormalform_main} gives the mass difference $M_0-M_{\rm sc}$ at fixed horizon area and charge. The two solutions have the same horizon area, so $S_{\rm sc}=S_{\rm RN}(M_0,Q)$. For the entropy comparison at equal mass and charge, we use the RN solution of mass $M_{\rm sc}$ and charge $Q$. Expanding its entropy about $M_0$ using the RN first law at fixed $Q$ gives $S_{\rm sc}-S_{\rm RN}(M_{\rm sc},Q)=(M_0-M_{\rm sc})/T_0$ to leading order. Eliminating $\Delta\alpha$ using the growth law~\eqref{eq:criticalgrowth}, we obtain
\begin{equation}
 \begin{aligned}
  \Gamma
  =\frac{J}{r_0^2+r_\infty^2}
  [\varphi(r_0)]^2
  +O\!\left(
  [\varphi(r_0)]^4
  \left|\ln\!\bigl(\varphi(r_0)^2\bigr)\right|
  \right),\qquad
  S_{\rm sc}-S_{\rm RN}
  =\frac{(r_0^2+r_\infty^2)^2}{4T_0J}
  \Gamma^2
  +O\!\left(
  \Gamma^3|\ln(M_0\Gamma)|
  \right).
 \end{aligned}
 \label{eq:dynamicstationary}
\end{equation}
The factor $r_0^2+r_\infty^2$ comes from the growth law~\eqref{eq:criticalgrowth}. It is the sum of the squared limiting values of $r\delta\varphi(r)$ at the horizon and at spatial infinity. For a given $\Gamma$ and reference RN background, Eq.~\eqref{eq:dynamicstationary} shows that both the squared stationary amplitude $[\varphi(r_0)]^2$ and the entropy difference $S_{\rm sc}-S_{\rm RN}$ are inversely proportional to the quartic mass coefficient $J/4$ at leading order. Dividing the rate of the second-order entropy contribution $(s^2/2)\delta^2S$ by the squared dynamical horizon amplitude $(s\delta\varphi)^2$ and using Eq.~\eqref{eq:entropytime}, we obtain
\begin{equation}
 \begin{aligned}
  \frac{1}{(\delta\varphi)^2}\frac{\dd}{\dd\tau}
  \left(\frac{\delta^2S}{2}\right)
  =\frac{r_0^2}{T_0}\Gamma^2
  =\frac{4r_0^2J}{(r_0^2+r_\infty^2)^2}
  (S_{\rm sc}-S_{\rm RN})
  +O\!\left(
  (\Delta\alpha)^3|\ln\Delta\alpha|
  \right).
 \end{aligned}
 \label{eq:dynamicstationaryentropy}
\end{equation}
At a given RN bifurcation and fixed horizon amplitude, the entropy-production rate during linear growth is proportional to the stationary entropy difference at leading order. By the growth law~\eqref{eq:criticalgrowth}, both quantities vanish as $(\Delta\alpha)^2$.

To test Eq.~\eqref{eq:dynamicstationary}, we compute $\Gamma$ and $S_{\rm sc}-S_{\rm RN}$ independently at the same $\alpha$, $r_0$, and $Q$ by the methods in Appendix~\ref{app:numericalmethods}. Evaluating $S_{\rm RN}$ at $M_{\rm sc},Q$, we test the leading coefficient of $\Gamma^2$ through the ratio
\begin{equation}
 \mathcal R=\frac{4T_0J}{(r_0^2+r_\infty^2)^2}
 \frac{S_{\rm sc}-S_{\rm RN}}{\Gamma^2},
 \qquad \lim_{\Delta\alpha\to0^+}\mathcal R=1.
 \label{eq:dynamicstationarytest}
\end{equation}

\begin{table}[htbp]
 \centering
 \begin{tabular}{cccc}
 \toprule
 $q$ & $\eta=10^{-3}$ & $\eta=10^{-4}$ & $\eta=10^{-5}$\\
 \midrule
 0.30 & 1.00196 & 1.00027 & 1.00003\\
 0.50 & 1.00197 & 1.00027 & 1.00003\\
 0.70 & 1.00195 & 1.00026 & 1.00003\\
 0.90 & 1.00168 & 1.00022 & 1.00003\\
 0.99 & 1.00075 & 1.00009 & 1.00001\\
 \bottomrule
 \end{tabular}
 \caption{Independent test of Eq.~\eqref{eq:dynamicstationary} at fixed reference horizon radius and charge. Each entry is $\mathcal R$, with $M_0=1$, $q=|Q|/M_0$, and $\eta=\Delta\alpha/\alpha_c$. The RN black hole has mass $M_{\rm RN}=M_{\rm sc}$ and the same charge as the scalarized solution.}
 \label{tab:dynamicstationary}
\end{table}

\FloatBarrier

In Table~\ref{tab:dynamicstationary}, $\mathcal R$ moves closer to unity as $\eta$ decreases for each sampled charge, supporting the $\Gamma^2$ relation and its coefficient. At $\eta=10^{-5}$, $|\mathcal R-1|<3.5\times10^{-5}$. The convergence checks change $\mathcal R$ by less than $4\times10^{-9}$ in relative terms, below the deviations from unity. We also use the same stationary solutions to test the amplitude in Eq.~\eqref{eq:stationary_amplitude}. The ratio of the computed squared horizon amplitude to its leading prediction approaches unity as $\Delta\alpha\to0^+$, with maximum deviations of about $1.6\times10^{-3}$, $1.6\times10^{-4}$, and $1.6\times10^{-5}$ at $\eta=10^{-3},10^{-4},10^{-5}$, respectively. 

\section{Conclusion and discussion}
\label{sec:conclusion}

For scalar perturbations with arbitrary angular dependence about nonextremal RN, the horizon Raychaudhuri equation and the modified canonical energy give $\delta^2 S=\delta^2 A_{\mathcal T}/4$ and $\Delta\bar{\cE}+T_H\Delta\delta^2S+\cF_\infty=0$. The dynamical entropy therefore has a local area interpretation and nonnegative production even when the exterior canonical energy has negative directions.

Near the first spherical instability, the critical scalar profile determines the growth law $\Gamma=C\Delta\alpha+O\!\left((\Delta\alpha)^2|\ln\Delta\alpha|\right)$. The horizon and infinity terms $r_+^2$ and $r_\infty^2$ in the denominator of $C$ also determine the absorbed and radiated flux fractions. At fixed horizon amplitude, the entropy-production rate vanishes as $(\Delta\alpha)^2$. Increasing $q$ can raise the absorbed fraction and slow entropy production when the decrease in scalar growth reduces the absorbed power.

With the exponential coupling, the quartic ADM mass coefficient at fixed horizon area and charge yields $c_4=\mathcal M_4/T_0=J/(4T_0)>0$ and links the stationary scalar amplitude to the RN growth rate. At fixed $Q$ and $\alpha$, the entropy difference is quadratic in $M-M_0$. The entropy and temperature are continuous at the bifurcation, whereas the inverse heat capacity has a finite jump of $-T_0J/(2M_2^2)$ from the RN to the scalarized branch. This relates the thermodynamic response at the bifurcation to the quartic mass coefficient and gives a thermodynamic characterization of the Landau-type continuous phase transition. At fixed horizon perturbation amplitude, the entropy-production rate during linear growth is proportional to the stationary entropy difference, with both scaling as $\Gamma^2$ at leading order. Independent numerical calculations support the predicted scalings of the growth rate, stationary amplitude, and stationary entropy difference.

The connection established here between early scalar growth, dynamical entropy production, and the stationary entropy difference applies near the first spherical instability of a nonextremal RN black hole. For the stationary analysis, we assume a smooth scalarized branch associated with a single critical mode and compare nearby equilibria at equal ADM mass and charge. Determining whether the black hole settles into a stationary state on this branch and what scalar amplitude it reaches requires following the nonlinear evolution. A weakly nonlinear equation for the scalar amplitude that incorporates metric and Maxwell backreaction, horizon absorption, and radiation to infinity could describe how the system approaches equilibrium. Comparison with fully nonlinear simulations would test how the quartic coefficient of the fixed-area ADM mass functional affects the final scalar amplitude. Higher-order terms in the scalar--Maxwell coupling can change how the stationary horizon amplitude scales with the charge-to-mass ratio~\cite{He:2026kasner}. A sixth-order entropy expansion with the electric charge as a control parameter has been developed near tricriticality~\cite{Yang:2026tricritical}. Determining the effective sixth-order mass coefficient at $\mathcal M_4=0$ would establish whether this tricritical scaling is realized when $\alpha$ varies at fixed horizon area and charge.

\section*{Acknowledgement}
This work is supported in part by the National Natural Science Foundation of China with grants No. 12475063, No. 12075232 and No. 12247103. 

\appendix

\section{Asymptotic behavior of the growing mode}
\label{app:tailamplitude}

We derive the corrections in Eqs.~\eqref{eq:tails} and~\eqref{eq:criticalgrowth} on a fixed nonextremal RN background. The order estimates here and in Eq.~\eqref{eq:tails} are written in units with $M_0=1$. With $\partial_{r_*}=N\partial_r$ and $V_0$ from Eq.~\eqref{eq:operator}, the critical equation~\eqref{eq:zeromode} becomes
\begin{equation}
 \frac{\dd^2(r\delta\varphi)}{\dd r_*^2}
 =V_0(r;\alpha_c)\,r\delta\varphi.
 \label{eq:tailcriticalradial}
\end{equation}
Rewriting the potential term gives
\begin{equation}
 \begin{aligned}
 (r\delta\varphi)L_0(\alpha_c)p
 =-(r\delta\varphi)\partial_{r_*}^2p
   +p\,\partial_{r_*}^2(r\delta\varphi)
 =-\partial_{r_*}\!\left[
 (r\delta\varphi)^2
 \partial_{r_*}\!\left(\frac{p}{r\delta\varphi}\right)
 \right].
 \end{aligned}
 \label{eq:tailgroundstateidentity}
\end{equation}
We multiply by $p/(r\delta\varphi)$ and integrate by parts. The decay of $p$ at both ends makes the boundary term vanish, giving
\begin{equation}
 \langle p,L_0(\alpha_c)p\rangle
 =\int_{-\infty}^{\infty}(r\delta\varphi)^2
 \left[\partial_{r_*}\left(\frac{p}{r\delta\varphi}\right)\right]^2
 \dd r_*\ge0.
\end{equation}
Multiplying Eq.~\eqref{eq:matchingoperators} by $p$, integrating over $r_*$, and using $0\le N\le1$ and $r\ge r_+$ gives $0<\Gamma^2\le\Delta\alpha Q^2/r_+^4$. Hence $\Gamma\to0^+$ as $\Delta\alpha\to0^+$. In this limit, we hold the origin of $r_*$ and the matching point $R_*\gg M_0$ fixed. The outer region is $r_*\ge R_*$.

For $\lambda>0$, take the trial function $u_\lambda=(r\delta\varphi)e^{-\lambda|r_*|}$. Its Rayleigh quotient for $L_0(\alpha_c)$ is $\lambda^2$ by the quadratic-form identity above, since $\bigl(\partial_{r_*}e^{-\lambda|r_*|}\bigr)^2=\lambda^2e^{-2\lambda|r_*|}$ almost everywhere. By the quadratic-form version of the Rayleigh--Ritz principle, the lowest eigenvalue $-\Gamma^2$ of $L_0(\alpha)$ is a lower bound for the Rayleigh quotient of $u_\lambda$. Evaluating this quotient using the potential shift in Eq.~\eqref{eq:matchingoperators} gives
\begin{equation}
 -\Gamma^2\le
 \lambda^2-\Delta\alpha\,
 \frac{\displaystyle\int_{-\infty}^{\infty}
 \frac{NQ^2}{r^4}u_\lambda^2\,\dd r_*}
 {\displaystyle\int_{-\infty}^{\infty}u_\lambda^2\,\dd r_*}.
\end{equation}
Moving the term proportional to $\Delta\alpha$ to the left gives an upper bound $\Gamma^2+\lambda^2$ on the resulting ratio. Setting $\lambda=\Gamma$ and multiplying by the positive denominator yields
\begin{equation}
 \Delta\alpha\int_{-\infty}^{\infty}
 \frac{NQ^2}{r^4}u_\Gamma^2\,\dd r_*
 \leq 2\Gamma^2\int_{-\infty}^{\infty}u_\Gamma^2\,\dd r_*.
\end{equation}
Using $\dd r_*=\dd r/N$, we find
\begin{equation}
 \begin{aligned}
 \int_{-\infty}^{\infty}\frac{NQ^2}{r^4}u_\Gamma^2\,\dd r_*
 =Q^2\int_{r_+}^{\infty}
 \frac{(\delta\varphi)^2}{r^2}e^{-2\Gamma|r_*|}\,\dd r
 \xrightarrow{\Gamma\to0^+}
 Q^2\int_{r_+}^{\infty}\frac{(\delta\varphi)^2}{r^2}\,\dd r>0.
 \end{aligned}
\end{equation}
The limit follows by dominated convergence, so the integral multiplying $\Delta\alpha$ is bounded below by a positive constant for sufficiently small $\Gamma$. Since $r\delta\varphi$ is bounded and $\int_{-\infty}^{\infty}e^{-2\Gamma|r_*|}\,\dd r_*=\Gamma^{-1}$, the integral on the right is bounded above by a constant times $\Gamma^{-1}$. These bounds imply $\Delta\alpha=O(\Gamma)$.

For the growing mode, we write $e^{\Gamma t}p=e^{\Gamma\tau}(e^{-\Gamma r_*}p)$ with the ingoing time $\tau=t+r_*$. Comparing Eqs.~\eqref{eq:unstablemode} and~\eqref{eq:horizonscalarmode} with the same amplitude $b$ gives
\begin{equation}
 \left.e^{-\Gamma r_*}p\right|_{r=r_+}=r_+.
 \label{eq:tailhorizonvalue}
\end{equation}
To determine the first radial derivative, we substitute $p=e^{\Gamma r_*}(e^{-\Gamma r_*}p)$ into Eq.~\eqref{eq:matchingoperators} and use $\dd/\dd r_*=N\dd/\dd r$. Dividing by $N$ outside the horizon gives
\begin{equation}
 N\frac{\dd^2(e^{-\Gamma r_*}p)}{\dd r^2}
 +\left(\frac{\dd N}{\dd r}+2\Gamma\right)
 \frac{\dd(e^{-\Gamma r_*}p)}{\dd r}
 =
 \frac{V_0}{N}e^{-\Gamma r_*}p.
\end{equation}
Taking the regular horizon limit with $N(r_+)=0$, $\left.\dd N/\dd r\right|_{r=r_+}=2\kappa$, and Eq.~\eqref{eq:tailhorizonvalue} gives
\begin{equation}
 \left.
 \frac{\dd(e^{-\Gamma r_*}p)}{\dd r}
 \right|_{r=r_+}
 =
 \frac{r_+}{2(\kappa+\Gamma)}
 \left.\frac{V_0}{N}\right|_{r=r_+}.
 \label{eq:tailhorizonderivative}
\end{equation}
The horizon-regular factor $e^{-\Gamma r_*}p$ depends smoothly on $\Gamma$ and $\Delta\alpha$. In a fixed neighborhood of $r_+$, Eqs.~\eqref{eq:tailhorizonvalue} and~\eqref{eq:tailhorizonderivative} give its first-order expansion,
\begin{equation}
 e^{-\Gamma r_*}p
 =
 r_+
 +\frac{r_+}{2(\kappa+\Gamma)}
 \left.\frac{V_0(r;\alpha)}{N(r)}\right|_{r=r_+}
 (r-r_+)
 +O\!\left((r-r_+)^2\right).
 \label{eq:tailhorizonexpansion}
\end{equation}
For $0<r-r_+\le M_0^2\Gamma$, we have $(r-r_+)/(\kappa+\Gamma)\le M_0^2\Gamma/\kappa$ because $\kappa>0$ is fixed. The horizon value of $V_0/N$ remains finite as $\alpha\to\alpha_c$, so the linear term in Eq.~\eqref{eq:tailhorizonexpansion} is $O(\Gamma)$. The higher-order terms are $O(\Gamma^2)$ since $(r-r_+)^2\le M_0^4\Gamma^2$. Multiplying by $e^{\Gamma r_*}$ gives
\begin{equation}
 p(r_*)=e^{\Gamma r_*}
 \left[r_++O(\Gamma)\right],
 \qquad r_*\to-\infty.
 \label{eq:radialhorizonerror}
\end{equation}
This establishes the near-horizon asymptotic form in Eq.~\eqref{eq:tails}. To determine the amplitude at infinity, we next estimate the horizon-normalized solution at a fixed exterior radius, where it can be matched to the decaying solution. For each pair $(\Gamma,\Delta\alpha)$ near $(0,0)$, let $p(r_*;\Gamma,\Delta\alpha)$ denote the horizon-regular solution of Eq.~\eqref{eq:matchingoperators} normalized by Eq.~\eqref{eq:tailhorizonvalue}. The decay condition at infinity selects the growing mode from this family. Data supplied by the regular horizon expansion~\eqref{eq:tailhorizonexpansion} at a fixed radius just outside the horizon depend smoothly on both parameters. Integrating the radial equation to the chosen $r_*$ preserves this smooth dependence. At $(\Gamma,\Delta\alpha)=(0,0)$, Eq.~\eqref{eq:tailcriticalradial} and the common horizon normalization give $p(r_*;0,0)=r\delta\varphi(r)$. Taylor expansion at fixed $r_*$ then gives
\begin{equation}
 \begin{aligned}
 p(r_*;\Gamma,\Delta\alpha)
 &=p(r_*;0,0)
 +\Gamma\left.\frac{\partial p}{\partial\Gamma}\right|_{(0,0)}
 +\Delta\alpha\left.\frac{\partial p}{\partial(\Delta\alpha)}\right|_{(0,0)}
 +O\!\left((\Gamma+\Delta\alpha)^2\right)\\ 
 &=r\delta\varphi(r)+O(\Gamma+\Delta\alpha).
 \end{aligned}
 \label{eq:tailregularsolution}
\end{equation}
The decaying solution of Eq.~\eqref{eq:matchingoperators} satisfies the integral equation~\cite{Ching:1995tail}
\begin{equation}
 p(r_*)=e^{-\Gamma r_*}
 \left[
 \frac{\delta\varphi_\infty(0)}{b}
 +\int_{r_*}^{\infty}
 \frac{1-e^{-2\Gamma(r_*'-r_*)}}{2\Gamma}
 V_0(r_*';\alpha)e^{\Gamma r_*'}p(r_*')
 \,\dd r_*'
 \right],
 \label{eq:tailvolterra}
\end{equation}
where $\delta\varphi_\infty(0)/b$ is its infinity amplitude. Using $0\leq [1-e^{-2\Gamma(r_*'-r_*)}]/(2\Gamma) \leq r_*'-r_*$ and $V_0=O(r_*^{-3})$ from Eq.~\eqref{eq:operator}, we obtain
\begin{equation}
 \begin{aligned}
 \int_{r_*}^{\infty}
 \frac{1-e^{-2\Gamma(r_*'-r_*)}}{2\Gamma}
 |V_0(r_*';\alpha)|\,\dd r_*'
 \leq
 \int_{r_*}^{\infty}
 (r_*'-r_*)|V_0(r_*';\alpha)|\,\dd r_*'
 =O\!\left(\frac{M_0}{r_*}\right)\ll1.
 \end{aligned}
 \label{eq:tailpotentialbound}
\end{equation}
Since $V_0,p>0$ in the outer region, differentiating Eq.~\eqref{eq:tailvolterra} shows that $e^{\Gamma r_*}p$ decreases for $r_*\ge R_*$. Taking $r_*=R_*$ in Eq.~\eqref{eq:tailvolterra} and using Eq.~\eqref{eq:tailpotentialbound} gives
\begin{equation}
 e^{\Gamma R_*}|p(R_*)|
 \le
 \left|\frac{\delta\varphi_\infty(0)}b\right|
 +O\!\left(\frac{M_0}{R_*}\right)
 e^{\Gamma R_*}|p(R_*)|.
 \label{eq:tailmaximumestimate}
\end{equation}
The coefficient $O(M_0/R_*)$ is small, so this inequality bounds $e^{\Gamma R_*}|p(R_*)|$ by a constant times the absolute value of the infinity amplitude. Using this bound in Eq.~\eqref{eq:tailvolterra} for $r_*\ge R_*$ gives
\begin{equation}
 p(r_*)=\frac{\delta\varphi_\infty(0)}b
 e^{-\Gamma r_*}
 \left[1+O\!\left(\frac{M_0}{r_*}\right)\right].
 \label{eq:tailradialcontrol}
\end{equation}

Integrating Eq.~\eqref{eq:tailcriticalradial} twice and using the falloff in Eq.~\eqref{eq:criticalfalloff} gives the integral equation for the critical profile,
\begin{equation}
 r\delta\varphi(r)
 =
 r_\infty+\int_{r_*}^{\infty}
 (r_*'-r_*)V_0(r_*';\alpha_c)
 r'\delta\varphi(r')\,\dd r_*'.
 \label{eq:criticalradialintegral}
\end{equation}

To compare the shapes of the two profiles, we divide Eq.~\eqref{eq:tailvolterra} by $[\delta\varphi_\infty(0)/b]e^{-\Gamma r_*}$ and Eq.~\eqref{eq:criticalradialintegral} by $r_\infty$, so that both profiles approach one at infinity. Subtracting the resulting equations gives the change in shape needed to match Eq.~\eqref{eq:tailregularsolution}. Using Eq.~\eqref{eq:matchingoperators}, we obtain
\begin{equation}
 \begin{aligned}
 \frac{be^{\Gamma r_*}p}{\delta\varphi_\infty(0)}
 -\frac{r\delta\varphi}{r_\infty}
 ={}&
 -\frac{\Delta\alpha Q^2}{r_\infty}
 \int_{r_*}^{\infty}
 \frac{1-e^{-2\Gamma(r_*'-r_*)}}{2\Gamma}
 \frac{N(r')\delta\varphi(r')}{(r')^3}
 \,\dd r_*'\\
 &-\int_{r_*}^{\infty}
 \left[
 r_*'-r_*-
 \frac{1-e^{-2\Gamma(r_*'-r_*)}}{2\Gamma}
 \right]
 V_0(r_*';\alpha_c)
 \frac{r'\delta\varphi(r')}{r_\infty}
 \,\dd r_*'\\
 &+\int_{r_*}^{\infty}
 \frac{1-e^{-2\Gamma(r_*'-r_*)}}{2\Gamma}
 V_0(r_*';\alpha)
 \left[
 \frac{be^{\Gamma r_*'}p(r_*')}
 {\delta\varphi_\infty(0)}
 -\frac{r'\delta\varphi(r')}{r_\infty}
 \right]\dd r_*'.
 \end{aligned}
 \label{eq:tailcomparison}
\end{equation}

In the first term of Eq.~\eqref{eq:tailcomparison}, changing variables with $\dd r_*'=\dd r'/N(r')$ cancels $N(r')$. Expanding the exponential in the remaining factor gives
\begin{equation}
 \begin{aligned}
 \frac{1-e^{-2\Gamma(r_*'-r_*)}}{2\Gamma}
 =
 \frac{2\Gamma(r_*'-r_*)+
 O\!\left(\Gamma^2(r_*'-r_*)^2\right)}
 {2\Gamma}
 =
 r_*'-r_*+
 O\!\left(\Gamma(r_*'-r_*)^2\right).
 \end{aligned}
 \label{eq:tailfactorexpansion}
\end{equation}
The correction in Eq.~\eqref{eq:tailfactorexpansion} is at most $\Gamma(r_*'-r_*)^2$ in absolute value. Since $\delta\varphi(r')/(r')^3=O((r')^{-4})$ by Eq.~\eqref{eq:criticalfalloff} and $r_*'\sim r'$, the leading integrand is $O((r')^{-3})$ and its correction is $O(\Gamma/(r')^2)$. It follows that the first term of Eq.~\eqref{eq:tailcomparison} is
\begin{equation}
 -\frac{\Delta\alpha Q^2}{r_\infty}
 \int_r^\infty
 (r_*'-r_*)\frac{\delta\varphi(r')}{(r')^3}
 \,\dd r'
 +O(\Gamma\Delta\alpha)
 =O(\Delta\alpha).
 \label{eq:tailcouplingintegral}
\end{equation}

For the second integral in Eq.~\eqref{eq:tailcomparison}, we split the range at $r_*'=\Gamma^{-1}$. On $r_*\le r_*'\le\Gamma^{-1}$, retaining the quadratic term of the exponential in Eq.~\eqref{eq:tailfactorexpansion} gives the bracket $\Gamma(r_*'-r_*)^2+O(\Gamma^2(r_*'-r_*)^3)$. Integrating $1/N(r')=1+2M_0/r'+O(M_0^2/(r')^2)$ gives $r_*'=r'+O(M_0\ln(r'/M_0))$ at large $r'$. Thus Eq.~\eqref{eq:operator} gives $V_0(r_*';\alpha_c) =2M_0/(r_*')^3+O(\ln(r_*'/M_0)/(r_*')^4)$, and Eq.~\eqref{eq:criticalfalloff} gives $r'\delta\varphi(r')/r_\infty=1+O(1/r_*')$. Combining the leading factors and their corrections gives
\begin{equation}
 \begin{aligned}
 &-2M_0\Gamma\int_{r_*}^{\Gamma^{-1}}
 \left[\frac{1}{r_*'}-\frac{2r_*}{(r_*')^2}
 +\frac{r_*^2}{(r_*')^3}\right]\dd r_*'
 +O\!\left(\Gamma^2(\Gamma^{-1}-r_*)\right)
 +O\!\left(\Gamma\int_{r_*}^{\infty}
 \frac{\ln(r_*'/M_0)}{(r_*')^2}\,\dd r_*'\right)
 +O\!\left(\int_{\Gamma^{-1}}^{\infty}
 \frac{\dd r_*'}{(r_*')^2}\right)
 \\
 &\quad=2M_0\Gamma\ln(M_0\Gamma)+O(\Gamma).
 \end{aligned}
 \label{eq:taillogintegral}
\end{equation}
In the first term, expanding $(r_*'-r_*)^2$ gives the three contributions in the integrand. Integration of the $1/r_*'$ contribution gives $2M_0\Gamma\ln(\Gamma r_*)$. Replacing $\ln(\Gamma r_*)$ by $\ln(M_0\Gamma)$ and integrating the other two terms change the result by $O(\Gamma)$ at fixed $r_*$. In the second term, the exponential correction $O(\Gamma^2(r_*'-r_*)^3)$ multiplies an $O((r_*')^{-3})$ factor. Since $r_*'-r_*\le r_*'$, the integrand is $O(\Gamma^2)$ over a length at most $\Gamma^{-1}$. The potential and profile corrections in the third term multiply $\Gamma(r_*'-r_*)^2$, giving an $O(\Gamma\ln(r_*'/M_0)/(r_*')^2)$ integrand that contributes $O(\Gamma)$ after integration. For the fourth term, $0\le r_*'-r_*-[1-e^{-2\Gamma(r_*'-r_*)}]/(2\Gamma)\le r_*'$. The integrand is then $O(1/(r_*')^2)$ for $r_*'>\Gamma^{-1}$, and $\int_{\Gamma^{-1}}^\infty\dd r_*'/(r_*')^2=\Gamma$. Together, the corrections give $O(\Gamma)$.

By Eq.~\eqref{eq:tailpotentialbound}, we can choose the fixed matching point $R_*$ so that for all $r_*\ge R_*$,
\begin{equation}
 \int_{r_*}^{\infty}
 \frac{1-e^{-2\Gamma(r_*'-r_*)}}{2\Gamma}
 |V_0(r_*';\alpha)|\,\dd r_*'
 \leq \frac12 .
 \label{eq:tailthirdfactor}
\end{equation}

The magnitudes of the first two terms in Eq.~\eqref{eq:tailcomparison} are bounded by their absolute integral estimates at $R_*$, since increasing $r_*$ narrows the integration range and decreases the factors that depend on $r_*'-r_*$ in both integrands. Because the normalized profile difference tends to zero at infinity, its largest absolute value occurs at some $r_*''\ge R_*$, with corresponding areal radius $r''$. At $r_*=r_*''$, Eq.~\eqref{eq:tailthirdfactor} bounds the third term by half of this largest value. Moving it to the left and using Eqs.~\eqref{eq:tailcouplingintegral} and~\eqref{eq:taillogintegral} gives
\begin{equation}
 \left|
 \frac{be^{\Gamma r_*''}p(r_*'')}{\delta\varphi_\infty(0)}
 -\frac{r''\delta\varphi(r'')}{r_\infty}
 \right|
 =O\!\left(\Delta\alpha+M_0\Gamma|\ln(M_0\Gamma)|\right).
 \label{eq:taildifferencebound}
\end{equation}
Applying this bound at the fixed matching point $R_*$ and using $e^{-\Gamma R_*}=1+O(\Gamma)$ gives
\begin{equation}
 p(r_*)=\frac{\delta\varphi_\infty(0)}{b}
 \left[
 \frac{r\delta\varphi(r)}{r_\infty}
 +O\!\left(\Delta\alpha+M_0\Gamma|\ln(M_0\Gamma)|\right)
 \right],
 \qquad r_*=R_*.
 \label{eq:tailfixedradius}
\end{equation}
Matching Eqs.~\eqref{eq:tailregularsolution} and~\eqref{eq:tailfixedradius} at $R_*$, where $r\delta\varphi(r)>0$, gives
\begin{equation}
 \delta\varphi_\infty(0)
 =br_\infty
 \left[
 1+O\!\left(\Delta\alpha+M_0\Gamma|\ln(M_0\Gamma)|\right)
 \right].
 \label{eq:tailamplitudematching}
\end{equation}
With $\Delta\alpha=O(\Gamma)$, the correction terms in Eqs.~\eqref{eq:tailregularsolution} and~\eqref{eq:tailamplitudematching} reduce to $O(\Gamma)$ and $O(M_0\Gamma|\ln(M_0\Gamma)|)$, respectively. For $r\ge\Gamma^{-1}$, $r_*\sim r$ gives $M_0/r_*=O(M_0\Gamma)$. Substituting Eq.~\eqref{eq:tailamplitudematching} into Eq.~\eqref{eq:tailradialcontrol} then gives
\begin{equation}
 p(r_*)=e^{-\Gamma r_*}
 \left[r_\infty+
 O\!\left(\Gamma|\ln(M_0\Gamma)|\right)\right],
 \qquad r_*\to+\infty.
 \label{eq:radialinfinityerror}
\end{equation}
This establishes the asymptotic behavior at infinity stated in Eq.~\eqref{eq:tails}. To relate $\Gamma$ to $\Delta\alpha$, we next derive Eq.~\eqref{eq:Wronskian}. Multiplying the second-derivative form of Eq.~\eqref{eq:matchingoperators} by $r\delta\varphi$ and subtracting $p$ times Eq.~\eqref{eq:tailcriticalradial} cancels the common potential $V_0(r;\alpha_c)$. The remaining terms give
\begin{equation}
 \begin{aligned}
 &\frac{\dd}{\dd r_*}\left[
 (r\delta\varphi)\frac{\dd p}{\dd r_*}
 -p\frac{\dd(r\delta\varphi)}{\dd r_*}
 \right]
 =(r\delta\varphi)\frac{\dd^2p}{\dd r_*^2}
 -p\frac{\dd^2(r\delta\varphi)}{\dd r_*^2}
 =\left(\Gamma^2-\Delta\alpha\frac{NQ^2}{r^4}\right)
 r\delta\varphi p.
 \end{aligned}
\end{equation}
The quantity in brackets vanishes at both ends because $p$ and $\dd p/\dd r_*$ decay and $r\delta\varphi$ and its derivative remain bounded. Integrating over the full radial range then gives Eq.~\eqref{eq:Wronskian}. We split the right-hand integral at fixed points near the horizon and in the outer region. Near the horizon, the normalized critical solution has $\delta\varphi=1+O(r-r_+)$. Equation~\eqref{eq:tailhorizonexpansion} then gives $r\delta\varphi p=e^{\Gamma r_*}[r_+^2+O(r-r_+)]$. The leading term integrates to $r_+^2/\Gamma+O(1)$, and the correction is integrable since $(r-r_+)/N$ is bounded at the horizon.

In the outer region, Eqs.~\eqref{eq:criticalfalloff}, \eqref{eq:tailradialcontrol}, and~\eqref{eq:tailamplitudematching} give $r\delta\varphi p=r_\infty^2 e^{-\Gamma r_*}[1+O(\Delta\alpha+M_0\Gamma|\ln(M_0\Gamma)|)+O(M_0/r_*)]$. Integration of the leading term gives $r_\infty^2/\Gamma+O(1)$. Splitting the integral of $e^{-\Gamma r_*}/r_*$ at $\Gamma^{-1}$ bounds its contribution by $O(|\ln(M_0\Gamma)|)$. Including the amplitude correction and the finite interval between the two ends, we obtain
\begin{equation}
 \Gamma\int_{-\infty}^{\infty}
 r\delta\varphi p\,\dd r_*
 =
 r_+^2+r_\infty^2
 +O\!\left(\Delta\alpha+M_0\Gamma|\ln(M_0\Gamma)|\right).
 \label{eq:wronskianrightintegral}
\end{equation}

For the left-hand integral, we use Eq.~\eqref{eq:tailgroundstateidentity} integrated from $r_*$ to infinity to control the difference between the profiles over the full radial range. This gives
\begin{equation}
 \begin{aligned}
 (r\delta\varphi)^2
 \frac{\dd}{\dd r_*}
 \left(\frac{p}{r\delta\varphi}\right)
 ={}&
 \Delta\alpha\int_{r_*}^{\infty}
 \frac{N(r')Q^2}{(r')^3}
 \delta\varphi(r')p(r_*')\,\dd r_*'
 -\Gamma^2\int_{r_*}^{\infty}
 r'\delta\varphi(r')p(r_*')\,\dd r_*'.
 \end{aligned}
\end{equation}
Here $r'$ and $r_*'$ are the areal radius and tortoise coordinate of the same integration point. The first term is $O(\Delta\alpha)$ uniformly in $r_*$, since $r\delta\varphi p$ is bounded and $N/r^4$ is integrable in $r_*$. Positivity and Eq.~\eqref{eq:wronskianrightintegral} bound the second term by $O(\Gamma)$. Since $r\delta\varphi$ is positive and tends to nonzero constants at both ends, it is bounded away from zero, giving
\begin{equation}
 \frac{\dd}{\dd r_*}
 \left(\frac{p}{r\delta\varphi}\right)
 =O(\Gamma+\Delta\alpha).
 \label{eq:tailratioderivative}
\end{equation}
At $R_*$, Eq.~\eqref{eq:tailregularsolution} gives $p/(r\delta\varphi)=1+O(\Gamma+\Delta\alpha)$. Since $r\delta\varphi$ is bounded, integrating Eq.~\eqref{eq:tailratioderivative} from $R_*$ to $r_*$ gives
\begin{equation}
 p=r\delta\varphi
 +O\!\left((\Gamma+\Delta\alpha)(1+|r_*|)\right).
 \label{eq:tailglobalestimate}
\end{equation}
Inserting Eq.~\eqref{eq:tailglobalestimate} into the left-hand integral of Eq.~\eqref{eq:Wronskian} and using $\dd r_*=\dd r/N$ gives the leading integrand $Q^2(\delta\varphi)^2/r^2$ in $r$. The corrections are integrable because $\delta\varphi$ is regular and $|r_*|$ grows only logarithmically near the horizon. At infinity, Eq.~\eqref{eq:criticalfalloff} and $r_*\sim r$ give sufficient decay even with the factor $|r_*|$. Thus
\begin{equation}
 \int_{-\infty}^{\infty}
 \frac{NQ^2}{r^3}\delta\varphi p\,\dd r_*
 =
 Q^2\int_{r_+}^{\infty}
 \frac{(\delta\varphi)^2}{r^2}\,\dd r
 +O(\Gamma+\Delta\alpha).
 \label{eq:wronskianleftintegral}
\end{equation}

Substituting Eqs.~\eqref{eq:wronskianrightintegral} and~\eqref{eq:wronskianleftintegral} into Eq.~\eqref{eq:Wronskian} gives $\Gamma/\Delta\alpha\to C>0$, with $C$ defined in Eq.~\eqref{eq:criticalgrowth}. It follows that $\Gamma=O(\Delta\alpha)$ and $|\ln(M_0\Gamma)|=|\ln\Delta\alpha|+O(1)$. The two integral remainders therefore give $\Gamma/\Delta\alpha=C+O(\Delta\alpha|\ln\Delta\alpha|)$, yielding
\begin{equation}
 \Gamma=C\Delta\alpha
 +O\!\left((\Delta\alpha)^2
 |\ln\Delta\alpha|\right).
\end{equation}
This establishes the growth-rate expansion stated in Eq.~\eqref{eq:criticalgrowth}.

\section{Stationary branch expansion near the bifurcation}
\label{app:branchresponse}

We evaluate $c_4$ in Eq.~\eqref{eq:quartic} using the stationary equations~\eqref{eq:staticodes} at fixed $Q$ and $\alpha=\alpha_c$, with $f=e^{\alpha\varphi^2}$. The branch expansion~\eqref{eq:branchseries} is supplemented by
\begin{align}
 r_h&=r_0+r_2[\varphi_h]^2+O([\varphi_h]^4),\nonumber\\
 \varphi&=\varphi_h\varphi_1+[\varphi_h]^3\varphi_3+O([\varphi_h]^5),\nonumber\\
 m&=M_0-\frac{Q^2}{2r}+[\varphi_h]^2m_2(r)+O([\varphi_h]^4),\nonumber\\
 \zeta&=[\varphi_h]^2\zeta_2(r)+O([\varphi_h]^4).
 \label{eq:radialbranch}
\end{align}
At fixed $r$, $m_2(r)$ and $\varphi_3(r)$ are the quadratic mass and cubic scalar corrections. The leading profile $\varphi_1$ satisfies Eq.~\eqref{eq:zeromode} with $\varphi_1(r_0)=1$. Expanding the metric equations~\eqref{eq:staticodes} to order $\varphi_h^2$ gives
\begin{equation}
 \begin{alignedat}{2}
  \frac{\dd m_2}{\dd r}
  &=\frac12r^2N_0
  \left(\frac{\dd\varphi_1}{\dd r}\right)^2
  -\frac{\alpha Q^2}{2r^2}(\varphi_1)^2,
  &\qquad m_2(r_0)&=\kappa_0r_0r_2,
  \\[6pt]
  \frac{\dd\zeta_2}{\dd r}
  &=-r\left(\frac{\dd\varphi_1}{\dd r}\right)^2,
  &\qquad \zeta_2(\infty)&=0.
 \end{alignedat}
 \label{eq:branchsecond}
\end{equation}
The boundary condition $m_2(r_0)=\kappa_0r_0r_2$ follows by expanding $m(r_h)=r_h/2$ with Eq.~\eqref{eq:radialbranch}. Integrating these equations using Eq.~\eqref{eq:zeromode} gives
\begin{equation}
 \begin{aligned}
  m_2(r)&=\kappa_0r_0r_2
  +\frac12r^2N_0\varphi_1\frac{\dd\varphi_1}{\dd r},\\
  \zeta_2(r)&=\int_r^\infty r'
  \left[\frac{\dd\varphi_1(r')}{\dd r'}\right]^2\,\dd r'.
 \end{aligned}
 \label{eq:branchintegrals}
\end{equation}
The scalar term in $m_2$ vanishes at both ends, giving $M_2=\kappa_0r_0r_2$. With $S_2=2\pi r_0r_2$, this agrees with Eq.~\eqref{eq:branchcoefficients}. Expanding the temperature in Eq.~\eqref{eq:thermodynamics} gives
\begin{equation}
 T_2=\frac1{4\pi}\left[
 r_2\left(-\frac1{r_0^2}+\frac{3Q^2}{r_0^4}\right)
 +\frac{\alpha Q^2}{r_0^3}
 -\zeta_2(r_0)
 \left(\frac1{r_0}-\frac{Q^2}{r_0^3}\right)\right].
 \label{eq:branchtemperature}
\end{equation}

We next determine $r_2$ by expanding the scalar equation to cubic order. Equation~\eqref{eq:radialbranch} gives
\begin{equation}
 e^{-\zeta}r^2N
 =r^2N_0-[\varphi_h]^2
 (2rm_2+\zeta_2r^2N_0)
 +O([\varphi_h]^4).
\end{equation}
At cubic order, the scalar equation in Eq.~\eqref{eq:staticodes} becomes
\begin{equation}
 \frac{\dd}{\dd r}
 \left(r^2N_0\frac{\dd\varphi_3}{\dd r}\right)
 +\frac{\alpha Q^2}{r^2}\varphi_3
 =
 \frac{\dd}{\dd r}
 \left[(2rm_2+\zeta_2r^2N_0)
 \frac{\dd\varphi_1}{\dd r}\right]
 +\frac{\alpha Q^2}{r^2}
 \left(\zeta_2\varphi_1+\alpha(\varphi_1)^3\right).
 \label{eq:branchcubic}
\end{equation}
Evaluating Eq.~\eqref{eq:radialbranch} at $r=r_h$ gives $\varphi_3(r_0)=-r_2\left.\frac{\dd\varphi_1}{\dd r}\right|_{r=r_0}$. We require $\varphi_3$ to be regular at $r_0$ and vanish at infinity. Multiplying Eq.~\eqref{eq:branchcubic} by $\varphi_1$ and integrating by parts, we find that Eq.~\eqref{eq:zeromode} and these boundary conditions make the left-hand integral vanish. The total derivative on the right leaves a horizon term. With $N_0(r_0)=0$, $\varphi_1(r_0)=1$, and $m_2(r_0)=\kappa_0r_0r_2$, the solvability condition is
\begin{equation}
 0=-2\kappa_0r_0^2r_2
 \left.\frac{\dd\varphi_1}{\dd r}\right|_{r=r_0}
 +\int_{r_0}^{\infty}\left[
 -(2rm_2+\zeta_2r^2N_0)
 \left(\frac{\dd\varphi_1}{\dd r}\right)^2
 +\frac{\alpha Q^2}{r^2}
 \left(\zeta_2(\varphi_1)^2+\alpha(\varphi_1)^4\right)
 \right]\dd r.
 \label{eq:branchsolvability}
\end{equation}
Horizon regularity in Eq.~\eqref{eq:zeromode} gives $\left.\frac{\dd\varphi_1}{\dd r}\right|_{r=r_0} =-\alpha Q^2/[r_0(r_0^2-Q^2)]$. Substituting $m_2$ from Eq.~\eqref{eq:branchintegrals} gives
\begin{equation}
 -2rm_2-\zeta_2r^2N_0
 =-2\kappa_0r_0r_2\,r
 -r^2N_0
 \left(r\varphi_1\frac{\dd\varphi_1}{\dd r}+\zeta_2\right),
 \label{eq:branchp2expanded}
\end{equation}
while multiplying Eq.~\eqref{eq:zeromode} by $\varphi_1$ gives
\begin{equation}
 \frac{\dd}{\dd r}
 \left(r^2N_0\varphi_1\frac{\dd\varphi_1}{\dd r}\right)
 =
 r^2N_0\left(\frac{\dd\varphi_1}{\dd r}\right)^2
 -\frac{\alpha Q^2}{r^2}(\varphi_1)^2.
 \label{eq:cloudtotalderivative}
\end{equation}
This identity allows us to integrate the $\zeta_2$ terms in Eq.~\eqref{eq:branchsolvability} by parts. Substituting $\dd\zeta_2/\dd r$ from Eq.~\eqref{eq:branchsecond} then gives
\begin{equation}
 \begin{aligned}
  \int_{r_0}^{\infty}\zeta_2
  \left[
  \frac{\alpha Q^2}{r^2}(\varphi_1)^2
  -r^2N_0\left(\frac{\dd\varphi_1}{\dd r}\right)^2
  \right]\dd r
  =
  \int_{r_0}^{\infty}
  \frac{\dd\zeta_2}{\dd r}
  r^2N_0\varphi_1\frac{\dd\varphi_1}{\dd r}\,\dd r
  =
  -\int_{r_0}^{\infty}
  r^3N_0\varphi_1
  \left(\frac{\dd\varphi_1}{\dd r}\right)^3\,\dd r.
 \end{aligned}
 \label{eq:branchredshiftintegral}
\end{equation}
The boundary terms vanish since $N_0(r_0)=0$ and $\varphi_1=O(r^{-1})$ at infinity. Substituting Eq.~\eqref{eq:branchp2expanded} into Eq.~\eqref{eq:branchsolvability} and using Eq.~\eqref{eq:branchredshiftintegral} to evaluate the integral containing $\zeta_2$, we obtain
\begin{equation}
 0=-2\kappa_0r_0^2r_2
 \left.\frac{\dd\varphi_1}{\dd r}\right|_{r=r_0}
 -2\kappa_0r_0r_2\int_{r_0}^{\infty}
 r\left(\frac{\dd\varphi_1}{\dd r}\right)^2\,\dd r
 +J,
 \label{eq:branchsolvabilityJ}
\end{equation}
where we define $J$ as the sum of the two integrals that remain after separating the term proportional to $r_2$,
\begin{equation}
 \begin{aligned}
 J&\equiv
 \int_{r_0}^{\infty}\left[
 \frac{\alpha_c^2Q^2}{r^2}(\varphi_1)^4
 -r^3N_0\varphi_1\left(\frac{\dd\varphi_1}{\dd r}\right)^3
 \right]\dd r+\int_{r_0}^{\infty}\zeta_2\left[
 \frac{\alpha_cQ^2}{r^2}(\varphi_1)^2
 -r^2N_0\left(\frac{\dd\varphi_1}{\dd r}\right)^2
 \right]\dd r\\
 &=\int_{r_0}^{\infty}\left[
 \frac{\alpha_c^2Q^2}{r^2}(\varphi_1)^4
 -2r^3N_0\varphi_1\left(\frac{\dd\varphi_1}{\dd r}\right)^3
 \right]\dd r.
 \end{aligned}
\end{equation}
The last equality uses Eq.~\eqref{eq:branchredshiftintegral} to evaluate the integral containing $\zeta_2$. This reproduces Eq.~\eqref{eq:quarticintegral}. In Eq.~\eqref{eq:branchsolvabilityJ}, we substitute the horizon derivative obtained from Eq.~\eqref{eq:zeromode} into the first term on the right-hand side and use Eq.~\eqref{eq:branchintegrals} to replace the integral in the second term with $\zeta_2(r_0)$. This gives
\begin{equation}
 \begin{aligned}
 r_2&=\frac{r_0^2J}{(r_0^2-Q^2)\zeta_2(r_0)-\alpha Q^2},\\
 M_2&=\frac{\kappa_0r_0^3J}{(r_0^2-Q^2)\zeta_2(r_0)-\alpha Q^2}.
 \end{aligned}
 \label{eq:branchsolved}
\end{equation}
To determine the sign of the denominator in Eq.~\eqref{eq:branchsolved}, we multiply Eq.~\eqref{eq:zeromode} by $2r\,\dd\varphi_1/\dd r$ and integrate by parts. Using Eqs.~\eqref{eq:branchintegrals} and~\eqref{eq:cloudtotalderivative}, we obtain
\begin{equation}
 (r_0^2-Q^2)\zeta_2(r_0)-\alpha_cQ^2
 =-2r_0\int_{r_0}^{\infty}r(r-r_0)
 \left(\frac{\dd\varphi_1}{\dd r}\right)^2\,\dd r<0.
\end{equation}
The strict inequality ensures that the expressions for $r_2$ and $M_2$ are well defined. Since $J>0$ for the first mode, both coefficients are negative, in agreement with Table~\ref{tab:quartic}. Substituting Eqs.~\eqref{eq:RNtemperaturederivative} and~\eqref{eq:branchtemperature} into Eq.~\eqref{eq:quartic} and using $M_2=\kappa_0r_0r_2$, we obtain
\begin{equation}
 c_4=
 \frac{M_2[(r_0^2-Q^2)\zeta_2(r_0)-\alpha Q^2]}
 {8\pi T_0^2r_0^3}
 =\frac{\pi J}{2\kappa_0}.
 \label{eq:branchentropycoefficient}
\end{equation}
The last equality follows by substituting $M_2$ from Eq.~\eqref{eq:branchsolved} and using $T_0=\kappa_0/(2\pi)$. Thus $c_4$ is determined by convergent integrals of the critical mode alone. For the first mode, the absence of zeros and the normalization $\varphi_1(r_0)=1$ give $\varphi_1>0$. Equation~\eqref{eq:zeromode} with $N_0(r_0)=0$ then implies $\dd\varphi_1/\dd r<0$ outside the horizon, so both terms in Eq.~\eqref{eq:quarticintegral} are positive.

\section{ADM mass functional and near-critical branch structure}
\label{app:constrainedmass}

\subsection{Exact ADM mass functional}

We construct the ADM mass functional for spherical, time-symmetric data with vanishing scalar momentum and a purely electric field. The inner boundary is fixed at the RN horizon radius $r_0$, with area $4\pi r_0^2$, while we vary the scalar profile at fixed charge $Q$ and coupling $\alpha$. For these data, the spatial metric and Hamiltonian constraint are
\begin{equation}
 \begin{gathered}
 \dd l^2=\frac{\dd r^2}{N}+r^2\dd\Omega_2^2,
 \qquad N=1-\frac{2m}{r},
 \\[4pt]
 \frac{\dd m}{\dd r}
 =\frac12r^2N\left(\frac{\dd\varphi}{\dd r}\right)^2
 +\frac{Q^2}{2f(\varphi)r^2},
 \qquad m(r_0)=\frac{r_0}{2}.
 \end{gathered}
 \label{eq:massconstraint}
\end{equation}
Spherical symmetry gives the spatial metric in areal radius $r$. The mass equation follows by contracting both indices of Eq.~\eqref{eq:einstein} with the unit normal to the spatial slice and using the spatial scalar curvature $4r^{-2}\dd m/\dd r$ together with Gauss's law in Eq.~\eqref{eq:scalarmaxwell}. At the inner boundary, $N(r_0)=0$, which fixes $m(r_0)=r_0/2$. We consider regular profiles with finite radial derivatives at $r_0$, $\varphi=O(r^{-1})$ and $\dd\varphi/\dd r=O(r^{-2})$ at infinity, $f>0$, and $N>0$ for $r>r_0$. For each trial scalar profile, define
\begin{equation}
 \zeta(r)=\int_r^\infty r'
 \left[\frac{\dd\varphi(r')}{\dd r'}\right]^2\,\dd r',
 \qquad
 \frac{\dd\zeta}{\dd r}
 =-r\left(\frac{\dd\varphi}{\dd r}\right)^2,
 \qquad \zeta(\infty)=0.
 \label{eq:massweight}
\end{equation}
On stationary solutions, $\zeta$ is the metric function in Eq.~\eqref{eq:staticansatz}. The constraint~\eqref{eq:massconstraint} is linear in $m$. Multiplying it by $e^{-\zeta}$ and integrating from $r_0$ to infinity gives the exact functional $\mathcal M[\varphi]=m(\infty)$,
\begin{equation}
 \mathcal M[\varphi]
 =\frac{r_0}{2}e^{-\zeta(r_0)}
 +\frac12\int_{r_0}^\infty e^{-\zeta(r)}
 \left[
 r^2\left(\frac{\dd\varphi}{\dd r}\right)^2
 +\frac{Q^2}{f(\varphi)r^2}
 \right]\dd r.
 \label{eq:constrainedmass}
\end{equation}
At $\varphi=0$, $\mathcal M[0]=M_0=(r_0^2+Q^2)/(2r_0)$. We restrict to a nonextremal RN background, $r_0>|Q|$. Eliminating the gravitational constraint follows the general approach of~\cite{Seifert:2007variational}.

In the first variation, $\delta\varphi$ denotes an arbitrary regular variation of the trial profile at fixed $r_0$, $Q$, and $\alpha$. Varying Eq.~\eqref{eq:massconstraint} with $\delta m(r_0)=0$ and using Eq.~\eqref{eq:massweight} gives
\begin{equation}
 \delta\mathcal M
 =\int_{r_0}^\infty e^{-\zeta}
 \left[
 r^2N\frac{\dd\varphi}{\dd r}
 \frac{\dd\delta\varphi}{\dd r}
 -\frac{Q^2}{2r^2f(\varphi)^2}
 \frac{\dd f}{\dd\varphi}\delta\varphi
 \right]\dd r.
 \label{eq:massfirstvariation}
\end{equation}
The boundary term from integration by parts vanishes by horizon regularity, $N(r_0)=0$, and the stated asymptotic falloff. At fixed $r_0,Q,\alpha$, imposing $\delta\mathcal M=0$ for all allowed $\delta\varphi$ gives
\begin{equation}
 \frac{\dd}{\dd r}
 \left(e^{-\zeta}r^2N\frac{\dd\varphi}{\dd r}\right)
 =-\frac{e^{-\zeta}Q^2}{2r^2f(\varphi)^2}
 \frac{\dd f}{\dd\varphi}.
 \label{eq:massextremum}
\end{equation}
This extremum condition, together with Eqs.~\eqref{eq:massconstraint} and~\eqref{eq:massweight}, reproduces the stationary equations~\eqref{eq:staticodes}.

\subsection{Quadratic and quartic expansion}

For $f=e^{\alpha\varphi^2}$, differentiate Eq.~\eqref{eq:massfirstvariation} about RN at fixed $r_0,Q,\alpha$ with an arbitrary regular $\delta\varphi$. There $\varphi=\zeta=0$, $N=N_0$, $\dd f/\dd\varphi=0$, and $\dd^2f/\dd\varphi^2=2\alpha$, giving
\begin{equation}
 \delta^2\mathcal M
 =\int_{r_0}^\infty
 \left[
 r^2N_0(\partial_r\delta\varphi)^2
 -\frac{\alpha Q^2}{r^2}(\delta\varphi)^2
 \right]\dd r
 =\cE=\bar{\cE}.
 \label{eq:masshessian}
\end{equation}
On a complete constant-$t$ RN slice, setting $\partial_t\delta\varphi=0$, $\ell=0$, and $\psi=\sqrt{4\pi}\,r\delta\varphi$ in Eq.~\eqref{eq:sphericalenergy} gives this integral. The radial boundary terms vanish by regularity and falloff. As the cuts approach the bifurcation sphere and spatial infinity, $B_H$ and $B_\infty$ vanish by regularity at $v=0$ and asymptotic falloff, respectively. The definition~\eqref{eq:modifiedcanonicalenergy} then gives $\bar{\cE}=\cE$ on this slice \cite{1306.6087}.

At $\alpha=\alpha_c$, we evaluate the second variation in Eq.~\eqref{eq:masshessian} on the normalized critical profile $\delta\varphi=\varphi_1$. At fixed $r_0$ and $Q$, varying the horizon amplitude $\varphi(r_0)$ scales the profile linearly along $\varphi_1$, so this second variation equals the second derivative of $\mathcal M$ with respect to the amplitude at the RN solution. At zero amplitude, only the term $\mathcal M_2[\varphi(r_0)]^2$ contributes to this derivative, giving $2\mathcal M_2$. We therefore obtain
\begin{equation}
 \begin{aligned}
 \mathcal M_2
 =\frac12\int_{r_0}^{\infty}\left[
 r^2N_0\left(\frac{\dd\varphi_1}{\dd r}\right)^2
 -\frac{\alpha_cQ^2}{r^2}(\varphi_1)^2
 \right]\dd r
 =\frac12\left[
 r^2N_0\varphi_1\frac{\dd\varphi_1}{\dd r}
 \right]_{r_0}^{\infty}=0.
 \end{aligned}
\end{equation}
Multiplying Eq.~\eqref{eq:zeromode} by $\varphi_1$ and integrating by parts gives the boundary expression, which vanishes by horizon regularity and decay at infinity. For the quartic term, we evaluate $\mathcal M$ on the trial profiles
\begin{equation}
 \varphi(r)=\varphi(r_0)\varphi_1(r).
 \label{eq:normalizedtrialprofile}
\end{equation}
These profiles have the chosen horizon value but need not solve the stationary scalar equation at finite amplitude. The mass function obtained from Eq.~\eqref{eq:massconstraint} has the expansion
\begin{equation}
 m=M_0-\frac{Q^2}{2r}
 +[\varphi(r_0)]^2h_2(r)
 +[\varphi(r_0)]^4h_4(r)
 +O([\varphi(r_0)]^6),
 \qquad h_2(r_0)=h_4(r_0)=0.
 \label{eq:fixedareamassseries}
\end{equation}
Here $h_2,h_4$ are the quadratic and quartic coefficients of the radial mass function at fixed area. Substituting this expansion into Eq.~\eqref{eq:massconstraint} and using Eq.~\eqref{eq:zeromode} gives
\begin{equation}
 \begin{aligned}
 h_2(r)&=\frac12r^2N_0\varphi_1
 \frac{\dd\varphi_1}{\dd r},
 \qquad h_2(\infty)=0,\\
 \frac{\dd h_4}{\dd r}
 &=-rh_2\left(\frac{\dd\varphi_1}{\dd r}\right)^2
 +\frac{\alpha_c^2Q^2}{4r^2}(\varphi_1)^4.
 \end{aligned}
 \label{eq:fixedareamassresponses}
\end{equation}
Integrating the quartic equation with $h_4(r_0)=0$ gives
\begin{equation}
 \begin{gathered}
 \mathcal M[\varphi(r_0)\varphi_1]
 =M_0+\mathcal M_4[\varphi(r_0)]^4
 +O([\varphi(r_0)]^6),\\[4pt]
 \mathcal M_4=\frac14\int_{r_0}^\infty
 \left[
 \frac{\alpha_c^2Q^2}{r^2}(\varphi_1)^4
 -2r^3N_0\varphi_1
 \left(\frac{\dd\varphi_1}{\dd r}\right)^3
 \right]\dd r
 =\frac J4>0.
 \end{gathered}
 \label{eq:fixedareaquartic}
\end{equation}
Taking $r\to\infty$ in Eq.~\eqref{eq:fixedareamassseries} gives the ADM mass $\mathcal M=m(\infty)$, whose coefficient of $[\varphi(r_0)]^4$ at fixed $r_0$ and $Q$ is $\mathcal M_4=h_4(\infty)$. The coefficient $M_4$ in Eq.~\eqref{eq:branchseries} belongs to the branch with varying $r_h$ at fixed $Q,\alpha$. Equation~\eqref{eq:quarticpositive} gives $c_4=\mathcal M_4/T_0$. At $q=0.7$ and $M_0=1$, direct evaluation gives $J=2.89580046$, $\mathcal M_4=0.72395011$, and $\mathcal M_4/T_0=18.71532791$, in agreement with Table~\ref{tab:quartic}.

\subsection{Local stationary branch}

We vary $\alpha$ near $\alpha_c$ at fixed $r_0,Q$. Combining the quadratic variation~\eqref{eq:masshessian} and the quartic coefficient~\eqref{eq:fixedareaquartic} gives
\begin{equation}
 \begin{aligned}
 \mathcal M-M_0
 ={}-\frac{Q^2\Delta\alpha}{2}[\varphi(r_0)]^2
 \int_{r_0}^\infty\frac{(\varphi_1)^2}{r^2}\,\dd r
 +\frac J4[\varphi(r_0)]^4
 +O\!\left(
 [\varphi(r_0)]^6
 +|\Delta\alpha|[\varphi(r_0)]^4
 +(\Delta\alpha)^2[\varphi(r_0)]^2
 \right).
 \end{aligned}
 \label{eq:massnormalform}
\end{equation}

We assume that the normalized critical mode is unique and keep the component of the scalar equation along that mode as a separate condition. The calculation also assumes that the remaining radial equations determine the profiles as smooth functions of $\varphi(r_0)$ and $\Delta\alpha$. Stationarity of the reduced mass with respect to $\varphi(r_0)$ is locally equivalent to the scalar equation along the critical mode. Corrections to the scalar field start at $[\varphi(r_0)]^3$ and $\Delta\alpha\,\varphi(r_0)$. At $\alpha=\alpha_c$, the terms in the quadratic variation~\eqref{eq:masshessian} that are linear in both $\varphi_1$ and the scalar-field corrections vanish after integration by parts using Eq.~\eqref{eq:zeromode}. The corrections therefore contribute only to the higher-order terms in Eq.~\eqref{eq:massnormalform}. Setting the derivative of Eq.~\eqref{eq:massnormalform} with respect to $\varphi(r_0)$ to zero at fixed $r_0,Q,\alpha$, and using the definition of $C$ in Eq.~\eqref{eq:criticalgrowth}, gives the stationary condition
\begin{equation}
 0=-C(r_0^2+r_\infty^2)\Delta\alpha\,\varphi(r_0)
 +J[\varphi(r_0)]^3
 +O\!\left(
 [\varphi(r_0)]^5
 +|\Delta\alpha|[\varphi(r_0)]^3
 +(\Delta\alpha)^2\varphi(r_0)
 \right).
 \label{eq:localstaticstationarity}
\end{equation}
For $J>0$ and small $\Delta\alpha>0$, the nonzero stationary extremum satisfies
\begin{equation}
 \begin{aligned}
 [\varphi(r_0)]^2
 &=\frac{C(r_0^2+r_\infty^2)}{J}\Delta\alpha
 +O((\Delta\alpha)^2),\\
 M_{\rm sc}-M_0
 &=-\frac{C^2(r_0^2+r_\infty^2)^2}{4J}
 (\Delta\alpha)^2
 +O\!\left((\Delta\alpha)^3\right).
 \end{aligned}
 \label{eq:localstaticbranch}
\end{equation}
At fixed $r_0,Q$, we have $S_{\rm sc}=S_0=\pi r_0^2$. For the entropy comparison we use RN at $M_{\rm RN}=M_{\rm sc}$ with the same $Q$ and $\alpha$. The first law of thermodynamics for RN at fixed $Q$ gives $S_{\rm RN}=S_0+(M_{\rm sc}-M_0)/T_0+O((M_{\rm sc}-M_0)^2)$, so $S_{\rm sc}-S_{\rm RN}=-(M_{\rm sc}-M_0)/T_0+O((M_{\rm sc}-M_0)^2)$. Substituting Eq.~\eqref{eq:localstaticbranch} gives
\begin{equation}
 S_{\rm sc}-S_{\rm RN}
 =\frac{C^2(r_0^2+r_\infty^2)^2}{4T_0J}
 (\Delta\alpha)^2
 +O\!\left((\Delta\alpha)^3\right)
 =c_4[\varphi(r_0)]^4+O([\varphi(r_0)]^6).
 \label{eq:localstaticentropy}
\end{equation}
Expressing $\Delta\alpha$ in terms of $\Gamma$ using Eq.~\eqref{eq:criticalgrowth} gives the entropy difference in Eq.~\eqref{eq:dynamicstationary}. With $\varphi_h=\varphi(r_0)$, the quartic form also agrees with Eq.~\eqref{eq:quartic}.

For a general even coupling $f=1+\alpha\varphi^2+\beta\varphi^4+O(\varphi^6)$, with $\beta$ the quartic coupling coefficient, the same constraint calculation at $\alpha=\alpha_c$ gives
\begin{equation}
 \mathcal M_4=\frac12\int_{r_0}^\infty
 \left[
 \frac{(\alpha_c^2-\beta)Q^2}{r^2}(\varphi_1)^4
 -r^3N_0\varphi_1
 \left(\frac{\dd\varphi_1}{\dd r}\right)^3
 \right]\dd r.
 \label{eq:generalmassquartic}
\end{equation}
The exponential coupling has $\beta=\alpha_c^2/2$ and recovers $J/4$ in Eq.~\eqref{eq:fixedareaquartic}. Under the same branch assumptions, $\mathcal M_4>0$ gives a branch for $\Delta\alpha>0$, whereas $\mathcal M_4<0$ gives a branch for $\Delta\alpha<0$. If $\mathcal M_4=0$, higher-order terms are needed.

\section{Numerical methods}
\label{app:numericalmethods}

This appendix describes the numerical calculations underlying Tables~\ref{tab:onsets}, \ref{tab:growthconvergence}, \ref{tab:fluxpartition}, \ref{tab:quartic}, and~\ref{tab:dynamicstationary}. We integrate the radial equations for the critical profile, the growing mode, and the stationary solutions using DOP853, an explicit eighth-order Runge--Kutta method with adaptive step-size control~\cite{Hairer:1993ode}.

\subsection{Critical scalar profile and growth coefficient}

With $M_0=1$, set $z=1-r_+/r$ and $\rho=r_-/r_+$ so that $z=0$ is the horizon and $z=1$ is spatial infinity. Then Eq.~\eqref{eq:zeromode} and the expressions for $r_\infty$ and $C$ in Eqs.~\eqref{eq:criticalfalloff} and~\eqref{eq:criticalgrowth} become
\begin{equation}
 \begin{gathered}
  \frac{\dd}{\dd z}\left[
  z(1-\rho+\rho z)
  \frac{\dd\delta\varphi}{\dd z}
  \right]+\alpha_c\rho\,\delta\varphi=0,\\
  \delta\varphi(0)=1,\qquad
  \delta\varphi(1)=0,\\[5pt]
  r_\infty=-r_+
  \left.\frac{\dd\delta\varphi}{\dd z}\right|_{z=1},
  \qquad
  C=\frac{Q^2}{r_+(r_+^2+r_\infty^2)}
  \int_0^1(\delta\varphi)^2\,\dd z.
 \end{gathered}
 \label{eq:numericalcoefficient}
\end{equation}
Regularity at the horizon gives
\begin{equation}
 \delta\varphi=1-\alpha_c\rho z/(1-\rho)+O(z^2).
\end{equation}
We start at $z=10^{-8}$ with the regular series through $z^{12}$ and adjust $\alpha_c$ until $|\delta\varphi(1)|<5\times10^{-15}$, using the baseline tolerances given below. Solving this boundary-value problem gives $r_\infty$ and the values of $\alpha_c$ and $M_0C$ listed in Table~\ref{tab:onsets}. We use the same profiles in Eqs.~\eqref{eq:normalizedentropyproduction} and~\eqref{eq:fluxpartition} to generate the charge-dependent curves and compute the horizon and infinity flux fractions listed in Table~\ref{tab:fluxpartition}. Applying the formulas in Appendix~\ref{app:branchresponse} to these profiles also gives $r_2/M_0$, $M_2/M_0$, and $c_4/M_0^2$ in Table~\ref{tab:quartic}.

\subsection{Unstable growth rate and convergence checks}

To obtain the two $R_\Gamma$ columns in Table~\ref{tab:onsets}, we compute $\Gamma$ independently by integrating Eq.~\eqref{eq:matchingoperators} in terms of the logarithmic derivative of $p$,
\begin{equation}
 \begin{aligned}
 \frac{\dd}{\dd r_*}
 \left(\frac{\partial_{r_*}p}{p}\right)
 =\frac{\partial_{r_*}^2p}{p}
 -\left(\frac{\partial_{r_*}p}{p}\right)^2
 =\Gamma^2+V_0(r;\alpha)
 -\left(\frac{\partial_{r_*}p}{p}\right)^2.
 \end{aligned}
\end{equation}
We integrate in $\ln[(r-r_+)/r_+]$, using the first-order horizon expansion from Eq.~\eqref{eq:tailhorizonderivative} at the inner boundary and the limiting value $-\Gamma$ from Eq.~\eqref{eq:tails} at the outer boundary. The growth rate $\Gamma$ is varied until the absolute difference of the logarithmic derivatives at the matching radius is below $5\times10^{-15}$ in units with $M_0=1$.

Table~\ref{tab:growthconvergence} lists the baseline values of $M_0\Gamma$ at $\eta=10^{-4}$. Its last three columns give the relative changes in $\Gamma$ when we tighten the tolerances, shift the integration boundaries and matching radius, and apply both changes, respectively. For all three checks, we keep $\alpha_c$ fixed at its full computed precision. We tighten the relative and absolute tolerances from $(3\times10^{-13},10^{-16})$ to $(4\times10^{-14},2\times10^{-17})$. In the boundary check, the position of the inner boundary specified by $(r_{\rm in}-r_+)/r_+$, the outer radius, and the matching radius change from $(5\times10^{-9},30/\Gamma,2r_+)$ to $(2.5\times10^{-9},45/\Gamma,2.5r_+)$.

\subsection{Stationary entropy differences and branch tests}

We integrate the scalar profile divided by $\varphi_h$ and the mass difference from RN at the same horizon radius divided by $r_h\varphi_h^2$. The integration begins with the regular horizon series at $1-r_h/r=5\times10^{-8}$ and proceeds to $1-r_h/r=1$ with the baseline tolerances, requiring $|\varphi(\infty)/\varphi_h|<5\times10^{-15}$. To independently check the $c_4/M_0^2$ entries in Table~\ref{tab:quartic} at $q=0.3,0.7,0.99$, we solve the stationary equations~\eqref{eq:staticodes} at fixed $Q$ and $\alpha=\alpha_c(q)$. For each prescribed $\varphi_h$, we adjust $r_h$ to obtain $\varphi(\infty)=0$ and compare the resulting solution with RN at equal mass and charge. Equation~\eqref{eq:quartic} gives $(S_{\rm sc}-S_{\rm RN})/(M_0^2\varphi_h^4)$ as $c_4/M_0^2$ plus a term proportional to $\varphi_h^2$ and corrections of order $\varphi_h^4$. We use $\varphi_h=0.01$ and $0.005$ to eliminate the term proportional to $\varphi_h^2$. 

To test Eq.~\eqref{eq:dynamicstationary}, we evaluate the ratio $\mathcal R$ defined in Eq.~\eqref{eq:dynamicstationarytest} for the three $\eta$ columns in Table~\ref{tab:dynamicstationary}. For each entry, we compute $\Gamma$ by the method described above and obtain the stationary entropy difference at the same $\alpha$, $r_0$, and $Q$. Outward integration of Eq.~\eqref{eq:staticodes} begins at the regular horizon at $r_h=r_0$, with the nonzero $\varphi_h$ adjusted until $\varphi\to0$ at infinity. The result gives $M_{\rm sc}=m(\infty)$, and we use Eq.~\eqref{eq:thermodynamics} to compute the two entropies from the respective horizon radii at equal mass and charge. We resolve the small entropy difference in Eq.~\eqref{eq:dynamicstationarytest} by integrating Eq.~\eqref{eq:massconstraint} directly for $m(r)-(M_0-Q^2/(2r))$. Applying the RN horizon condition $N=0$ from Eq.~\eqref{eq:RN} at $M_{\rm sc}$ and $M_0$ gives 
\begin{equation}
 2(M_{\rm sc}-M_0)
 =[r_+(M_{\rm sc},Q)-r_0]
 \left[1-\frac{Q^2}{r_0r_+(M_{\rm sc},Q)}\right].
 \label{eq:RNmassdifference}
\end{equation}
Combining this relation with $S_{\rm sc}-S_{\rm RN} =\pi[r_0^2-r_+^2(M_{\rm sc},Q)]$ from Eq.~\eqref{eq:thermodynamics} gives
\begin{equation}
 S_{\rm sc}-S_{\rm RN}
 =-\frac{
 2\pi[r_0+r_+(M_{\rm sc},Q)](M_{\rm sc}-M_0)}
 {1-Q^2/[r_0r_+(M_{\rm sc},Q)]}.
 \label{eq:stableentropydifference}
\end{equation}
With $r_+(M_{\rm sc},Q)$ the RN outer horizon radius, this form avoids subtracting nearly equal areas. For the check of $\mathcal R$, we use the tightened tolerances and shifted growth-mode boundaries given above. To recompute $\alpha_c$, we start the critical-profile integration at $z=5\times10^{-9}$. The stationary profile integration starts at $1-r_h/r=2.5\times10^{-8}$. We use the same stationary solutions to test Eq.~\eqref{eq:stationary_amplitude} by comparing $[\varphi(r_0)]^2$ with $C(r_0^2+r_\infty^2)\Delta\alpha/J$, using $C$, $J$, and $r_\infty$ from the critical scalar mode. 

\IfFileExists{ptmri8t.tfm}{\renewcommand{\rmdefault}{ptm}}{}
\renewcommand{\sfdefault}{phv}
\renewcommand{\ttdefault}{pcr}
\normalfont
\ifrevtexavailable\else
\bibliographystyle{unsrtnat}
\fi
\bibliography{mainRef}
\end{document}